\documentclass[aps,prd,onecolumn,10pt,superscriptaddress,nofootinbib,floatfix,longbibliography]{revtex4-2}
\usepackage{amsmath,amssymb,bm,graphicx,booktabs,xcolor}
\usepackage[colorlinks=true,linkcolor=blue!55!black,citecolor=blue!55!black,urlcolor=blue!55!black]{hyperref}
\hypersetup{pdftitle={Mode-resolved vacuum birefringence and dichroism of vortex photons in intense laser fields},pdfauthor={Xue Gong and Ji-Yuan Liu}}
\newcommand{\dd}{\mathrm{d}}
\newcommand{\ii}{\mathrm{i}}
\newcommand{\av}[1]{\left\langle #1\right\rangle}
\newcommand{\fig}[1]{Fig.~\ref{#1}}
\newcommand{\eq}[1]{Eq.~(\ref{#1})}
\newcommand{\mic}{\,\mu\mathrm{m}}

\newcommand{\Xc}{X_{\mathrm c}}
\newcommand{\Sc}{S_{\mathrm c}}
\newcommand{\Bc}{B_{\mathrm c}}
\newcommand{\col}{\mathrm{col}}
\begin{document}
\title{Mode-resolved vacuum birefringence and dichroism\\of vortex photons in intense laser fields}
\author{Xue Gong}
\email{xuegong@email.tjut.edu.cn}
\author{Ji-Yuan Liu}
\email{liujy@tjut.edu.cn}
\affiliation{Tianjin Key Laboratory of Quantum Optics and Intelligent Photonics, School of Physical Science and Technology, Tianjin University of Technology, Tianjin 300384, China}

\begin{abstract}
A circularly polarized high-energy photon beam centered on a radially or azimuthally polarized laser pulse can acquire substantial local linear polarization even when its azimuthally integrated linear Stokes components vanish. For a vortex photon, the information lost in this average survives in the coherence between two outgoing modes of opposite helicity whose orbital angular momenta differ by two units. We calculate their populations and interference from the one-loop QED polarization operator in the locally constant crossed-field approximation. The optical theorem relates polarization-dependent attenuation to nonlinear Breit--Wheeler pair creation. Both phase retardation and differential absorption contribute to helicity conversion, while pair loss preferentially depletes the most strongly illuminated rays. For unit incident winding in a focused 266-J, 25-fs pulse at 800 nm, the helicity-flip probability per incident photon peaks at 3.69\% near 0.984 GeV. For outgoing windings $-1$ and $+1$, a common radial propagation operator preserves the overlap of the two radial envelopes even when their shapes differ. For a radial pump, the in-phase port difference per incident photon measures half the difference between the mean eigenstate transmissions. This relation requires full collection, mode compensation that preserves radius and a calibrated phase reference. The other quadrature gives the attenuation-weighted average of the sine of the retardance. These observables distinguish dispersive and absorptive responses at energies with nearly equal conversion yields.
\end{abstract}
\maketitle

\section{Introduction}\label{sec:intro}

An intense laser pulse changes both the phase and the polarization of a high-energy photon beam passing through it. In quantum electrodynamics (QED), a virtual electron--positron pair couples the probe to the laser field. The difference in phase velocity between the two polarization eigenstates produces vacuum birefringence. At energies where real pair creation becomes appreciable, the two states can also be depleted at different rates, producing vacuum dichroism~\cite{Review,Dinu,Meuren}.

For a linearly polarized plane wave the eigenaxes are fixed. For a probe linearly polarized at $45^\circ$ to these axes, the relative phase shift generates a circular Stokes component, while selective loss favors the more transparent linear polarization. Bragin \textit{et al.}~\cite{Bragin} showed how these signatures coexist even when a substantial fraction of the photons is lost. The optical theorem relates the imaginary part of the forward amplitude to nonlinear Breit--Wheeler pair creation~\cite{Meuren}. Inferring the real part from absorption requires spectral information beyond the energy of the probe~\cite{Pulse}.

The observation of positrons in collisions of backscattered photons with a laser pulse~\cite{E144} established experimental access to the inelastic channel. The polarization dependence of the pair spectrum~\cite{Seipt,Tang} allows pair conversion to serve as a polarimeter for high-energy photons produced in laser--electron collisions~\cite{King,Borysov}. When emission and propagation occur in the same pulse, polarization-dependent pair creation can itself polarize the surviving beam~\cite{Lv,Gamma} and modify the angular distribution of the pairs~\cite{Lv2}. The polarization of the emerging radiation can also retain information about the birefringent phase accumulated after emission~\cite{Wang}.

In a focused laser the probe samples a range of field strengths and polarization directions. The angular distribution of vacuum diffraction depends on the beam widths, relative displacement and probe propagation~\cite{Xray,Offset,Parax,Math}. The laser mode enters explicitly in the polarization tensor for Hermite--Gaussian and Laguerre--Gaussian fields~\cite{Mosman}. Spatial variations of the Stokes parameters can even be used to image a photon background~\cite{Kaz}. For an axisymmetric, circularly polarized probe centered on a radially or azimuthally polarized pulse, the induced linear polarization rotates with position around the beam axis. In a fixed laboratory basis the two linear Stokes components vary as combinations of $\cos 2\phi$ and $\sin 2\phi$, where $\phi$ is the azimuth. Integration over the azimuth cancels these components at each radius regardless of the local degree of linear polarization.

This second angular harmonic corresponds to coherence between photon modes whose orbital angular momenta differ by two units. A paraxial vortex photon with azimuthal phase $e^{\ii\ell\phi}$ carries orbital angular momentum (OAM) $\ell$ about its propagation axis in units of $\hbar$~\cite{Allen,Bliokh}. In high-energy scattering, resolving angular modes can reveal phases lost in momentum averages~\cite{Ivanov,GuoReview,Ivanov26}. Compton backscattering can transfer angular momentum to energetic photons~\cite{Serbo,LiaoTrade}. For intense pulses, Ababekri \textit{et al.}~\cite{LaserElectron} showed how laser polarization affects the motion of a vortex electron described by a Volkov--Bessel state. Laser spin can contribute to the OAM of a photon emitted by nonlinear Compton scattering~\cite{AbSpin,Jiang}. Resolving all three particle modes reveals the role of the symmetry of the driving wave in this transfer~\cite{Liao}. In the crossed process the outgoing pair can likewise be analyzed in angular momentum modes~\cite{AbPair}.

The electron wave packet and the laser spectrum influence which angular modes are populated coherently in emission~\cite{Zuo,Zhou}. Ren \textit{et al.}~\cite{Ren} showed that the two circular components of an elliptically polarized laser can generate opposite photon helicities correlated with opposite unit windings. For a selected recoil and spin channel the laser ellipticity controls the relative amplitudes and hence the spin--orbit nonseparability of the emitted photon. Each mode in this superposition has zero total angular momentum along the beam axis. In the propagation problem considered here, the probe initially occupies one of the two modes. Forward scattering generates the other, so their amplitude ratio and relative phase probe the complex response of the vacuum.

Angular momentum transfer through the QED vacuum has been explored in elastic photon--photon scattering~\cite{Abou}, in the scattering of overlapping Laguerre--Gaussian beams~\cite{Dumlu} and in light scattered by an intense vortex laser~\cite{Bu}. In the radial and azimuthal pulses considered here, no additional scalar azimuthal phase is imposed on the vector field. The polarization eigenaxes rotate once around the beam, as in an optical $q$ plate~\cite{Marrucci}. Differential attenuation can drive conversion in this geometry even at zero retardance~\cite{Brasselet}. Patterned liquid crystals exhibit both contributions~\cite{Savarese}. In the laser-driven vacuum their relative strengths vary across the probe and with its energy according to the same one-loop polarization operator.

The central question addressed here is whether the coherence between outgoing angular modes can distinguish the dispersive and absorptive responses of the QED vacuum when azimuthally integrated polarimetry loses this information. We calculate the survival and helicity conversion probabilities together with two interference quadratures for a vortex photon traversing a focused vector pulse. Compensating the difference in winding before interference makes the signed transmission difference and a phase-sensitive moment accessible in the same pair of modes. Reversing the incident winding at fixed radial density leaves the local conversion yield unchanged but changes how the two modes propagate. This comparison identifies when diffraction can mimic dichroism.

The remainder of this paper is organized as follows. Section~\ref{sec:transport} relates polarization transport in the focused pulse to the pair spectrum. Section~\ref{sec:conversion} examines the energy dependence of conversion and loss. Section~\ref{sec:radial} treats radial propagation and finite collection, and Section~\ref{sec:tests} describes the interference measurement and its sensitivity to alignment and phase calibration. Section~\ref{sec:end} presents the conclusions.

\section{Polarization transport in a focused vector pulse}\label{sec:transport}

\begin{figure}[tbp]
\centering
\includegraphics[width=.96\linewidth]{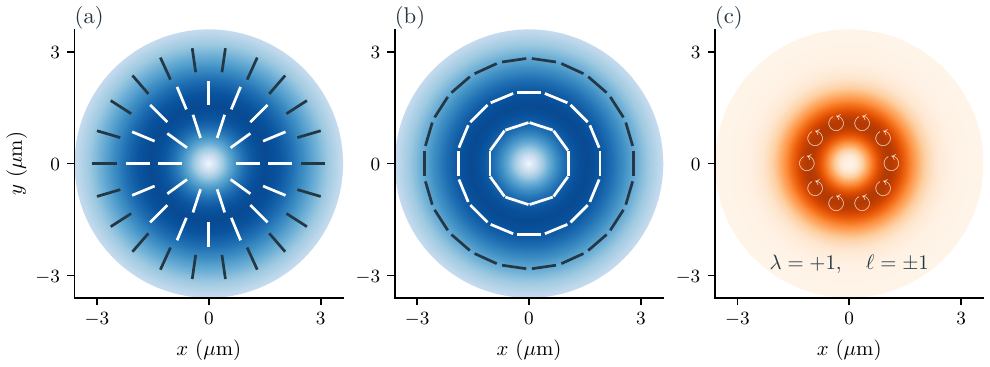}
\caption{Transverse structure at the common waist. The probe moves toward the reader and the laser away from the reader. In (a) and (b) shading gives the peak magnitude of the effective transverse field, normalized to its ring maximum, and the line segments indicate local eigenaxes. In (c) shading denotes the incident photon density for either sign of unit winding. Panels (a) and (b) refer to radial and azimuthal polarization, respectively. Circular arrows indicate the common polarization. The pulse parameters are given in Table~\ref{tab:input}.}
\label{geometry}
\end{figure}

The photon travels along $+z$ through the focus of a laser propagating along $-z$ (\fig{geometry}). We use $g_{\mu\nu}=\mathrm{diag}(1,-1,-1,-1)$, positive frequencies proportional to $\exp(-\ii q\cdot x)$, and $\hbar=c=1$ unless units are displayed. The incident photon has central energy $E_\gamma$ and four-momentum $q^\mu=E_\gamma(1,0,0,1)$. Its wave number is $k_\gamma=E_\gamma$ in these units, or $E_\gamma/(\hbar c)$ in inverse length. For a field tensor $F$ with electric and magnetic fields $\mathbf E$ and $\mathbf B$, define the effective transverse field $\bm{\mathcal E}=(E_x-B_y,E_y+B_x)$. The invariant photon parameter is
\begin{equation}
 \chi=\frac{|e|\sqrt{-(Fq)^2}}{m_e^3}
 =\frac{E_\gamma}{m_e}\frac{|\bm{\mathcal E}|}{E_{\rm cr}},
 \label{chi}
\end{equation}
where $E_{\rm cr}=m_e^2/|e|$ for electron mass $m_e$ and charge magnitude $|e|$. In SI field units $\mathbf B$ in this combination is multiplied by $c$. For a counterpropagating plane wave $|\bm{\mathcal E}|=2|\mathbf E|$. The longitudinal electric field cancels in the invariant in \eq{chi} for an axial null ray. Its presence is nevertheless required by the focused field geometry.

\begin{figure}[tbp]
\centering
\includegraphics[width=.88\linewidth]{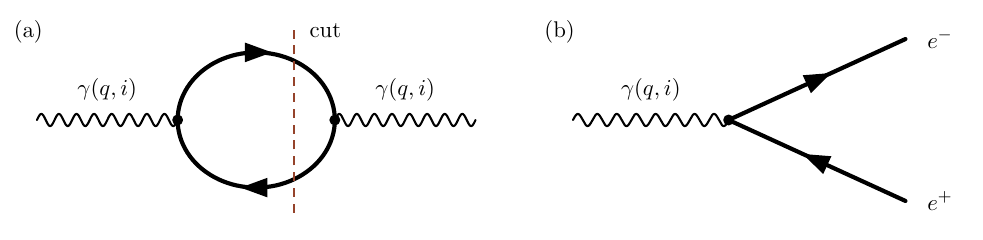}
\caption{(a) Forward scattering of a photon of momentum $q$ and polarization $i$ by the one-loop polarization operator. The dashed line crosses the two charged propagators of the pair-production cut. (b) Nonlinear Breit--Wheeler amplitude on the left of the cut. Wavy lines denote probe photons. Thick lines denote the electron Green function in the laser and the outgoing field-dressed states, with arrows following fermion flow. The prescribed laser is included in these lines.}
\label{pairfig}
\end{figure}

The elastic and inelastic channels of a single probe photon are related by unitarity. In the Furry picture~\cite{Furry} the prescribed pulse enters the charged-particle wave functions and Green function to all orders. The first elastic correction contains a closed electron loop with two probe vertices. Cutting the two charged lines places the intermediate electron and positron in physical states in the same background [\fig{pairfig}]. The pulse can supply the momentum required for this cut even for a real incident photon.

With $\mathcal S=1+\ii\mathcal T$ and one-particle normalization $2p^0(2\pi)^3\delta^3(\mathbf p-\mathbf p')$ for each spin label, unitarity gives $-\ii(\mathcal T-\mathcal T^\dagger)=\mathcal T^\dagger\mathcal T$. For a normalized incident packet $|\gamma_i\rangle$, the intermediate states at order $\alpha$ in the coupling to the quantized field are electron--positron pairs~\cite{Meuren},
\begin{equation}
 2\,\mathrm{Im}\,\langle\gamma_i|\mathcal T^{(2)}|\gamma_i\rangle
 =\sum_{s_-,s_+}\int\dd\Pi_-\,\dd\Pi_+
 \left|\langle p_-,s_-\,;\,p_+,s_+|\mathcal T^{(1)}|\gamma_i\rangle\right|^2 .
 \label{unitarity}
\end{equation}
Here $\dd\Pi_\pm=\dd^3p_\pm/[(2\pi)^3 2p_\pm^0]$, and the superscripts count vertices with the quantized field. The connected amplitudes include momentum exchange with the pulse. Pair creation by the pump alone is negligible. Equation~(\ref{unitarity}) fixes the absorptive part of the forward amplitude. We evaluate the dispersive part directly from the same loop.

In the locally constant crossed-field approximation (LCFA), the projections of $Fq$ and $\widetilde Fq$ onto the transverse plane define two linear eigenpolarizations, where $\widetilde F$ is the dual field tensor. Axis 1 lies along $\bm{\mathcal E}$ and axis 2 perpendicular to it. For spacelike polarization vectors $\Lambda_i$ of unit norm, the transverse part of the polarization tensor is $-\sum_i p_i\Lambda_i^\mu\Lambda_i^\nu$. Expanding the pole condition $q_i^2=p_i$ for the dressed momentum $q_i$ at fixed energy gives the refractive index shift $n_i-1=-p_i/(2E_\gamma^2)$ to first order in $p_i/E_\gamma^2$. The extra phase in a slice of thickness $\dd z$ is thus $-p_i\dd z/(2E_\gamma)$. Writing $p_i=-(\alpha m_e^2/\pi)\mu_i$ with fine-structure constant $\alpha$, and defining $\mathcal W=4/(1-\nu^2)$ and $\rho=(\mathcal W/\chi)^{2/3}$ for the loop parameter $\nu$, we obtain~\cite{Bragin}
\begin{equation}
 \mu_i(\chi)=-\frac{\pi}{3}\int_{-1}^{1}\dd \nu\,
 c_i(\mathcal W)\frac{\mathrm{Gi}'(\rho)+\ii\mathrm{Ai}'(\rho)}{\rho},
 \label{kernel}
\end{equation}
with $c_1=\mathcal W-1$ and $c_2=\mathcal W+2$. Here $\mathrm{Gi}$ and $\mathrm{Ai}$ are the Scorer and Airy functions. Since $\mathrm{Ai}'(\rho)<0$ for positive $\rho$, the imaginary parts of $\mu_i$ are positive. Thus $\mathrm{Im}\,p_i<0$ and both eigenmodes attenuate in the chosen convention.

For an eigenaxis fixed along the ray, the amplitude transmission is $t_i=\exp(\ii\Phi_i-L_i)$ with
\begin{equation}
 \Phi_i+\ii L_i=\frac{\alpha m_e^2}{2\pi E_\gamma}
 \int \dd z\,\mu_i\big[\chi(\mathbf r,z,t=z)\big].
 \label{phase}
\end{equation}
Here $\mathbf r=(r\cos\phi,r\sin\phi)$ is the transverse position and the pulse centers coincide at $t=z=0$. The intensity transmission on this ray is $|t_i|^2=e^{-2L_i}$. For a plane wave with wave vector $k_L$ and phase $\varphi=k_L\cdot x$, $\dd\varphi/\dd z=k_L\cdot q/E_\gamma$ along the ray, giving the denominator $k_L\cdot q$ in the laser-phase integral. For energies in eV and $z$ in meters, the right-hand side of \eq{phase} requires a factor $1/(\hbar c)$.

\begin{figure}[tbp]
\centering
\includegraphics[width=.96\linewidth]{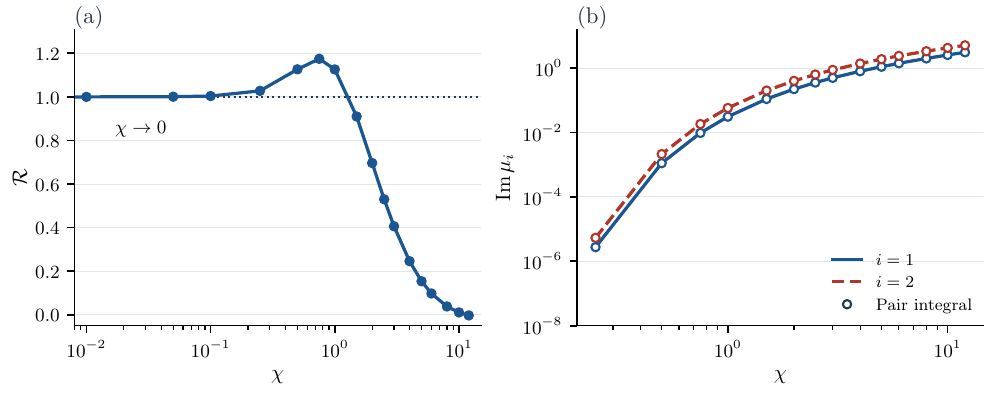}
\caption{One-loop crossed-field response. (a) Ratio $\mathcal R$ of the real splitting to its weak-field value (dotted limit at unity). (b) Absorptive parts from \eq{kernel} (lines) and the independently integrated pair spectrum in Appendix~\ref{ap:kernel} (circles). The logarithmic scales resolve the onset of pair production. The kernel is shown over a wider interval than the focal values used in the energy scan.}
\label{fig:kernel}
\end{figure}

When the pair formation interval is short compared with the scale of field variation, the optical theorem takes a local form. The pair creation rate per unit length for a photon reaching position $(\mathbf r,z)$ in eigenpolarization $i$ is
\begin{equation}
 W_i(\mathbf r,z)=2\,\frac{\partial L_i(\mathbf r,z)}{\partial z}=-\frac{\mathrm{Im}\,p_i}{E_\gamma}
       =\int_0^1\dd s\,\frac{\dd W_i^{\rm BW}}{\dd s},
 \label{rate}
\end{equation}
where $L_i(\mathbf r,z)$ is the attenuation exponent accumulated up to $z$ and $s$ is the electron fraction of the incoming light-front momentum. The last expression integrates the spin-summed nonlinear Breit--Wheeler spectrum for that polarization~\cite{Seipt,Tang}. Figure~\ref{fig:kernel}(b) compares the two evaluations of $W_i$ after removal of the common prefactor. Appendix~\ref{ap:kernel} establishes their equivalence in a crossed field. For a general finite pulse, unitarity constrains the full amplitude in \eq{unitarity}.

Birefringence is appreciable before the onset of strong absorption. At low $\chi$ the Euler--Heisenberg result is $\mathrm{Re}\,\mu_i\simeq(4,7)_i\chi^2/45$~\cite{EH}, while pair creation is exponentially suppressed by $\exp[-8/(3\chi)]$. The ratio $\mathcal R=15\,\mathrm{Re}(\mu_2-\mu_1)/\chi^2$ in \fig{fig:kernel}(a) measures the departure from this weak-field splitting. Between $\chi=1$ and $2$, the ratio of the real splitting to its weak-field value decreases from above unity to about $0.7$, while the absorptive parts increase by roughly a factor of seven. Rays near the intensity maximum can therefore lose much more flux than neighboring rays for a comparable phase delay. At $\chi\gg1$ the one-loop crossed-field eigenvalues scale as $\chi^{2/3}$. The phase and optical depth per unit length also contain the factor $1/E_\gamma$ in \eq{phase}, and at sufficiently high energy the local approximation itself can fail in a finite pulse~\cite{Podszus}.

For a two-component transverse envelope $\mathbf a$, define $\mathsf D$ and $\Gamma$ by rotating the local diagonal phase and probability rates into the laboratory frame. The forward propagation equation reads
\begin{equation}
 \partial_z\mathbf a=\left[\frac{\ii}{2k_\gamma}\nabla_\perp^2+
                 \ii\mathsf D-\frac12\Gamma\right]\mathbf a ,
 \label{transport}
\end{equation}
where $\mathsf D$ has eigenvalues $\dd\Phi_i/\dd z$ and the positive semidefinite matrix $\Gamma$ has eigenvalues $W_i$. The loss per unit length, $\int\dd^2r\,\mathbf a^\dagger\Gamma\mathbf a$, depends on the photon population that survives to $z$. Exponentiation resums successive forward insertions of the one-loop operator and allows substantial depletion even for a small local index shift. We follow the primary photon up to pair creation, neglecting irreducible higher loops and subsequent radiation by the pair. If the eigenaxes rotate along a ray, the evolution must be ordered in $z$. In the radial and azimuthal pulses, each straight ray parallel to the beam axis encounters a fixed pair of linear eigenaxes.

For such a ray the intensity optical depth is $\tau_i(\mathbf r,z)=\int_{-\infty}^z W_i(\mathbf r,z')\,\dd z'$. Weighting the local rate by the surviving population gives the probability of pair creation along the ray,
\begin{equation}
 P_{{\rm pair},i}(\mathbf r)=\int_{-\infty}^{\infty}\dd z\, W_i(\mathbf r,z)e^{-\tau_i(\mathbf r,z)}
                 =1-e^{-2L_i(\mathbf r)}.
 \label{depletion}
\end{equation}
In the limit of small optical depth the incident-density average of \eq{depletion} reduces to the leading probability in \eq{unitarity} within the LCFA. A circular probe populates the two eigenaxes equally. Preferential depletion of one component induces a local linear Stokes component along the more transparent axis. The spatial orientation of this axis determines the angular dependence of the transmitted polarization.

The laser field is built from propagating Fourier components. For frequency $\Omega$, transverse wave number $\kappa$ and wave-vector azimuth $\varphi_k$, put $k_z=-\sqrt{\Omega^2-\kappa^2}$ and $p_L=\kappa w_L$, where $w_L$ is the transverse scale of the pump. Up to a real energy normalization the positive-frequency electric field is
\begin{equation}
 \mathbf E^{(+)}(\mathbf x,t)=\mathcal N
 \int_0^\infty\dd\Omega\int\frac{\dd^2 k_\perp}{(2\pi)^2}
 \,\mathbf e_L(\mathbf k)\,p_L
 \exp\left[-\frac{p_L^2}{4}-\frac{(\Omega-\omega_L)^2}{2\sigma_L^2}
       +\ii\mathbf k\cdot\mathbf x-\ii\Omega t\right].
 \label{field}
\end{equation}
The real field is $2\,\mathrm{Re}\,\mathbf E^{(+)}$ and the magnetic spectrum follows by taking $\hat{\mathbf k}\times\mathbf e_L$. With $\sin\theta=\kappa/\Omega$, the radial polarization vector is $\cos\theta\,\hat{\bm\kappa}+\sin\theta\,\hat{\mathbf z}$ and the azimuthal one is $\hat{\mathbf z}\times\hat{\bm\kappa}$. Both satisfy transversality exactly. In a fixed circular basis the two transverse components of each vector carry opposite unit windings. Angular integration gives the same magnitude of the effective transverse field for both pulses, with the polarization eigenaxes rotated by $\pi/2$. In the control pulse we multiply the transverse projection of $\hat{\mathbf x}$ by the scalar phase factor $\exp(\ii\varphi_k)$. Its polarization axis remains nearly fixed.

The pulse energy $U=-\int\dd t\,\dd^2r\,(\mathbf E\times\mathbf B)_z$ fixes $\mathcal N$ in Heaviside--Lorentz units. The envelope power follows from the flux $2\,\mathrm{Re}[\mathbf E^{(+)}\times\mathbf B^{(+)*}]$. The carrier angular frequency is $\omega_L=2\pi c/(800\,\mathrm{nm})$ in SI units and the spectral width is $\sigma_L=\sqrt{4\ln2}/\tau$, with $\tau$ the nominal intensity full width at half maximum. At the reference waist and fixed pulse energy, all three pumps have essentially the same peak envelope power (Table~\ref{tab:input}). Their instantaneous fields differ substantially. The peak longitudinal component reaches about 27\% of the peak transverse component for the electric field of the radial pulse and the magnetic field of the azimuthal pulse.

\begin{table}[tbp]
\caption{Head-on reference configuration. The probe energy is the comparison point for all mode and calibration tests. The quoted peak $\chi$ resolves the carrier near the bright ring.}
\label{tab:input}
\centering
\begin{tabular}{@{}lr@{\qquad}lr@{}}
\toprule
Pump & Value & Probe or interaction & Value\\
\midrule
Wavelength & 800 nm & Photon energy $E_\gamma$ & 1.12324 GeV\\
Duration $\tau$ & 25 fs & Waist $w_\gamma$ & $1.545\mic$\\
Energy & 266 J & Incident helicity $\lambda$ & $+1$\\
Peak envelope power & 9.995 PW & Reference winding $\ell$ & $-1$ or $+1$\\
Spectrum scale $w_L$ & $2.207\mic$ & Peak $\chi$ & 1.994\\
Effective strength $\xi_{\rm eff}$ & 149.5 & Probe Rayleigh range $z_R$ & 6.79 km\\
\bottomrule
\end{tabular}
\end{table}

The incident helicity vector is $\mathbf e_\lambda=(\hat{\mathbf x}+\ii\lambda\hat{\mathbf y})/\sqrt2$. For helicity $\lambda=\pm1$ and integer winding $\ell$, its scalar amplitude is $f_\ell(r)e^{\ii\ell\phi}/\sqrt{2\pi}$. The lowest-radial-index Laguerre--Gaussian (LG) envelope is
\begin{equation}
 f_\ell(r)=\frac{2}{w_\gamma\sqrt{|\ell|!}}
 \left(\frac{\sqrt2 r}{w_\gamma}\right)^{|\ell|}
 \exp(-r^2/w_\gamma^2).
 \label{probe}
\end{equation}
The normalization is $\int_0^\infty r\,\dd r\,|f_\ell|^2=1$. Unless specified otherwise we use the energy and helicity in Table~\ref{tab:input}. The waist fixes both the radial extent sampled in the pump and the diffraction scale of the transmitted beam. The underlying normalized one-photon packet has axial angular momentum $m=\ell+\lambda$ in the helicity convention of Appendix~\ref{ap:modes}. The identification of the scalar winding with orbital projection is paraxial~\cite{Bliokh}. Here $1/(k_\gamma w_\gamma)=1.14\times10^{-10}$ rad. The small angular spread also permits a common axial ray direction in \eq{chi}.

The probe Rayleigh range $z_R=k_\gamma w_\gamma^2/2$ exceeds the $50\mic$ interaction length by eight orders of magnitude. Diffraction of the probe is negligible during the collision and becomes important over the much longer distance to a detector. We therefore use \eq{phase} for propagation through the pulse and evolve the transmitted modes freely beyond it.

The validity of a local description of the electron loop depends instead on the formation length. In a finite plane wave, direct comparison with the nonlocal amplitude at $\xi=8$ and nominal $\chi_0=1$ gives differences below 1\% in both retardance and perpendicular optical depth (Appendix~\ref{ap:kernel}). Here $\xi$ is the potential amplitude in units of $m_e/|e|$. For the focused pulse, the equivalent strength $\xi_{\rm eff}=|e|\max|\bm{\mathcal E}|/(2m_e\omega_L)$ implies a short formation length near the bright ring. The field gradients and invariants in the wings and near nodes require a separate assessment. The plane-wave comparison sets no error bound for this geometry.

\section{Conversion and pair loss}\label{sec:conversion}

Consider a linear eigenaxis at angle $\psi$ to the $x$ axis. Projecting the circular input onto the two axes and recombining the transmitted amplitudes gives
\begin{equation}
 \mathbf a_{\rm out}=\frac{e^{\ii\ell\phi}}{\sqrt{2\pi}}
 \left[u(r)\,\mathbf e_\lambda+
 e^{2\ii\lambda\psi}v(r)\,\mathbf e_{-\lambda}\right].
 \label{branches}
\end{equation}
Here $u=f_\ell(t_1+t_2)/2$ and $v=f_\ell(t_1-t_2)/2$. Projection onto the first eigenaxis supplies a phase $e^{\ii\lambda\psi}$, and projection onto the second replaces $\psi$ by $\psi+\pi/2$. For the unchanged helicity the phases of projection and recombination cancel. For the reversed helicity they add, and the two perpendicular eigenaxes contribute with opposite signs. Consequently the flipped amplitude vanishes when the complex eigenvalues coincide, even if the pulse strongly refracts and absorbs the incident wave.

For a radial pump $\psi=\phi$. The flipped branch then has winding $\ell+2\lambda$, the change required by conservation of $J_z$ in the axially symmetric field. For an azimuthal pump $\psi=\phi+\pi/2$, the same branch acquires a minus sign. This sign is observable in interference with the retained amplitude. Neither intensity changes on interchanging the pumps.

The same angular factor occurs in a $q$ plate with unit axis winding~\cite{Marrucci}, and Brasselet's treatment of unequal amplitude transmissions~\cite{Brasselet} contains both terms in \eq{branches}. The projected $x$-polarized pulse of Section~\ref{sec:transport} separates the effect of a unit scalar phase winding from that of rotating polarization eigenaxes. For unit incident winding and $\lambda=+1$, the three Maxwell pulses give nearly the same total helicity conversion at the reference energy. The radial and azimuthal pumps direct the entire converted amplitude into order $\ell+2$, whereas the projected linear pump leaves almost all of it in order $\ell$. Only $3.7\times10^{-7}$ per incident photon reaches $\ell+2$ in the latter case. Imposing a strictly fixed axis at the same scalar field history gives zero in that channel. This auxiliary control isolates the effect of axis rotation from the small variations required by transversality in the focused linear pulse.

Write $\delta=\Phi_2-\Phi_1$ for the retardance, $\Sigma=L_1+L_2$ for the mean intensity optical depth, and $d=L_2-L_1$ for half the difference of the intensity optical depths. Denote the incident radial average by $\langle g\rangle=\int r\,\dd r\,|f_\ell|^2g$. The probabilities per incident photon for helicity retention and helicity flip are $A=\int r\,\dd r\,|u|^2$ and $B=\int r\,\dd r\,|v|^2$, respectively. Their sum is the survival probability
\begin{equation}
 S=A+B=\av{e^{-\Sigma}\cosh d}.
 \label{survival}
\end{equation}
The two eigenpolarizations contribute incoherently to $S$ but interfere in the helicity difference $A-B=\langle e^{-\Sigma}\cos\delta\rangle$. The conversion probability thus separates into two terms,
\begin{equation}
 B=\underbrace{\av{e^{-\Sigma}\sin^2(\delta/2)}}_{B_{\rm c}}
   +\underbrace{\av{e^{-\Sigma}\sinh^2(d/2)}}_{B_{\rm d}} .
 \label{decomp}
\end{equation}
Even at zero retardance, unequal attenuation prevents the two eigenpolarizations from canceling in the flipped channel. To isolate this effect, we replace the two optical depths by their mean at each radius while retaining the physical phase shifts. The resulting control has conversion $\Bc$ and survival $\Sc=\langle e^{-\Sigma}\rangle$, so $S-\Sc=2B_{\rm d}$ at equal incident flux. A refractive phase common to both eigenpolarizations can redistribute light in angle but cannot by itself change the helicity.

The local conversion law in \eq{decomp} also describes patterned optical media. With the same depth conventions it agrees with Eq.~(8) of Savarese \textit{et al.}~\cite{Savarese}, who observed a conversion maximum under voltage tuning and residual diffraction orders where retardance alone would suppress them. In the QED vacuum, the loop in \eq{kernel} determines the joint variation of $\delta$, $\Sigma$ and $d$ with radius and energy. This dependence determines which parts of the incident packet contribute to the maximum.

At the reference energy the lossless dispersive calculation gives about 8\% conversion. Including mean attenuation reduces the dispersive contribution to 2.87\% of the incident flux. Differential absorption supplies 20.3\% of the full conversion probability through $B_{\rm d}$. This decomposition separates terms in the intensity of a single coherent amplitude. Since only 43\% of the photons survive, the absolute yield of 3.60\% corresponds to a converted fraction of 8.43\% among survivors.

\begin{figure}[tbp]
\centering
\includegraphics[width=.96\linewidth]{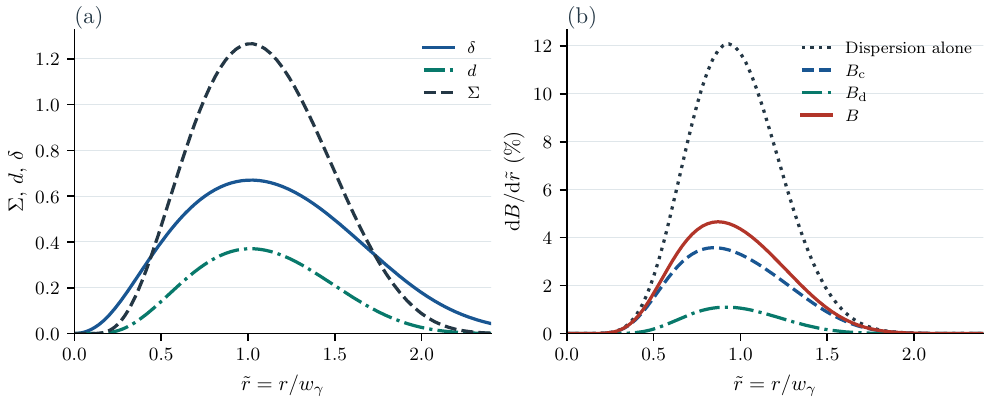}
\caption{Radial origin of the conversion signal at the reference energy. (a) Mean optical depth $\Sigma$, half-difference $d$ and retardance $\delta$ (radians) along individual rays. (b) Probability per unit $\tilde r=r/w_\gamma$ for unit winding. The two terms of \eq{decomp} sum to the full result. The dotted curve sets both losses to zero. The profiles use a carrier-resolved longitudinal step of 6.25 nm.}
\label{ring}
\end{figure}

The largest retardance occurs near the ring of strongest pair production [\fig{ring}]. In the absence of absorption this region dominates conversion. Depletion shifts the relative weight toward the inner flank of the ring, where a larger fraction of the incident light survives. Both the depth and the incident radial density $r|f_\ell|^2$ enter this balance.

The mean square radius of the packets in \eq{probe} is $(|\ell|+1)w_\gamma^2/2$. At fixed waist, moving from a Gaussian to unit winding transfers weight from the weakly illuminated center to the bright ring (Table~\ref{tab:sizes}). Matching the rms radii reduces the difference in conversion between these two inputs. The double-winding mode still samples a narrower range of radii at fixed rms size, so the three yields remain distinct. A more restrictive comparison removes only the phase $e^{\ii\ell\phi}$ while keeping $f_\ell$. That annular input gives exactly the same local sampling and total conversion. Its outgoing winding is different, which affects angular selection downstream.

\begin{table}[tbp]
\caption{Survival and absolute conversion per incident photon in the radial pulse at 1.12324 GeV. The first comparison fixes $w_\gamma=1.545\mic$ and the second fixes $\sqrt{\langle r^2\rangle}=1.545\mic$. The pump energy and focus are unchanged.}
\label{tab:sizes}
\centering
\begin{tabular}{c ccc ccc}
\toprule
&\multicolumn{3}{c}{Fixed waist}&\multicolumn{3}{c}{Fixed rms radius}\\
\cmidrule(lr){2-4}\cmidrule(lr){5-7}
$|\ell|$ & rms radius ($\mu$m) & $S$ & $B$ & $w_\gamma$ ($\mu$m) & $S$ & $B$\\
\midrule
0 &1.092 &0.58732&0.02715&2.185&0.52448&0.03071\\
1 &1.545 &0.42740&0.03605&1.545&0.42740&0.03605\\
2 &1.892 &0.42156&0.03642&1.261&0.38695&0.03796\\
\bottomrule
\end{tabular}
\end{table}

\begin{figure}[tbp]
\centering
\includegraphics[width=.97\linewidth]{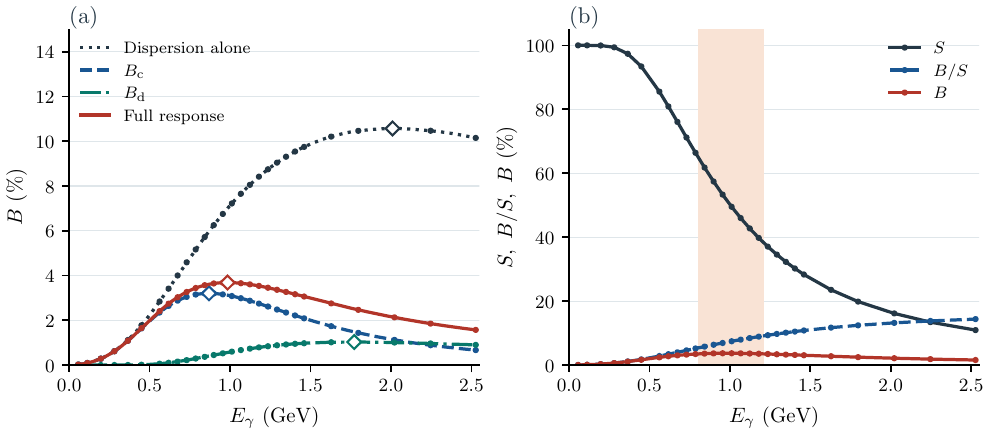}
\caption{Energy dependence for either sign of unit winding at fixed pump and probe waists. (a) Absolute conversion in the lossless dispersive calculation, the mean-attenuation control $B_{\rm c}$, the differential term $B_{\rm d}$ and the full calculation. Dots give direct evaluations. Diamonds give separate bounded optimizations of the propagation calculation. The shape-preserving piecewise cubic Hermite curves through both sets of points guide the eye. (b) Survival $S$, conversion per survivor $B/S$ and conversion per incident photon $B$, all in percent. Straight segments join the direct samples. Shading marks the energies giving at least 95\% of the maximum absolute yield.}
\label{energy}
\end{figure}

The lossless curve in \fig{energy}(a) already has a maximum. At small $\chi$ the quadratic splitting and the factor $1/E_\gamma$ in \eq{phase} give a retardance proportional to $E_\gamma$. As the real splitting departs from this limit, the phase delay begins to decrease first on the most strongly illuminated rays. The peak in the radially averaged lossless conversion, about 10.6\% near 2.01 GeV, thus reflects the energy dependence of the dispersive response itself.

Pair creation shifts this maximum to lower energies by depleting precisely the rays with the largest phase delay. With mean attenuation alone the maximum of $\Bc$ lies near 0.87 GeV. Differential absorption is still increasing the conversion there, displacing the maximum of the full yield to 0.984 GeV. At this energy, about half of the incident photons survive, with 3.69\% of the incident flux emerging in the opposite-helicity mode. The maximum is broad, with $B$ within 5\% of its peak from 0.81 to 1.20 GeV. At higher energies $B/S$ continues to rise over the range shown in \fig{energy}(b), even as the absolute yield declines. A larger converted fraction among survivors can therefore coincide with fewer converted photons at fixed incident flux.

The shift in peak energy can be understood by differentiating the local integrand before averaging. For fixed mode profile, with a dot denoting $\partial/\partial\ln E_\gamma$ at fixed pump,
\begin{equation}
 2\dot B=\av{e^{-\Sigma}\left[
 \sin\delta\,\dot\delta+\sinh d\,\dot d-
 (\cosh d-\cos\delta)\dot\Sigma\right]} .
 \label{slope}
\end{equation}
The first two terms describe the change in conversion along surviving rays, while the last accounts for the decrease in their weight. The peak is therefore sensitive to the radial profiles of both beams. At fixed pulse energy a wider focus ($w_L=3.5\mic$) shifts the peak to about 2.5 GeV and reduces the maximum yield to 1.8\%. A tighter focus ($w_L=1.5\mic$) gives the opposite trend, with a maximum near 0.58 GeV. This last waist is less than two laser wavelengths, so the local prediction there serves as a measure of sensitivity to the field profile.

\section{Radial modes and propagation of coherence}\label{sec:radial}

Reversing the incident winding at fixed helicity leaves the two radial intensities at the exit unchanged. The converted field nevertheless acquires a different angular spectrum because its winding changes from $\ell+2\lambda$ to $-\ell+2\lambda$. For an outgoing mode $g_j(r)e^{\ii j\phi}/\sqrt{2\pi}$ of order $j$, the radial part of the transverse Fourier amplitude is
\begin{equation}
 \widetilde g_j(K)=(-\ii)^{|j|}\int_0^\infty r\,\dd r\,J_{|j|}(Kr)\,g_j(r),
 \label{hankel}
\end{equation}
where the transverse wave number $K$ corresponds to a small angle $K/k_\gamma$. For a localized field with a nonzero leading radial moment, $J_{|j|}(Kr)$ gives an amplitude proportional to $K^{|j|}$ close to the axis. With $\lambda=+1$, an incident winding of $-2$ produces a flipped component of order zero that can remain finite on axis, where the retained component vanishes. Reversing the incident winding gives a flipped component of order four. The corresponding conversion probabilities inside a narrow cone scale as $K_{\max}^2$ and $K_{\max}^{10}$, respectively. These powers follow from the angular orders and persist in the weak-field limit, where the flipped amplitude is proportional to $f_\ell\delta$.

\begin{figure}[tbp]
\centering
\includegraphics[width=.97\linewidth]{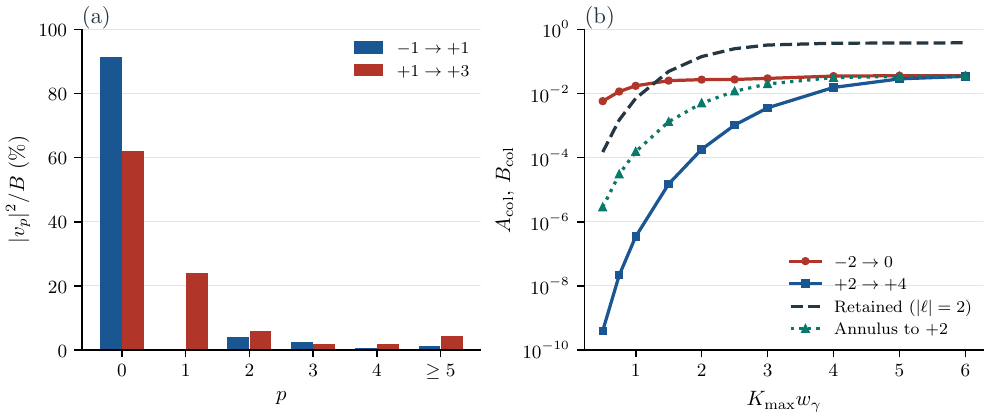}
\caption{Radial decomposition and angular collection for the radial pulse of Table~\ref{tab:input}. (a) LG weights $|v_p|^2/B$ at radial index $p$, normalized within the converted branch at the incident waist scale. (b) Absolute probability in a transverse-momentum disk. The two double-winding inputs have the same retained distribution. The constant-phase annulus has radial envelope $f_1$ and flips into order two. The angular cutoff is dimensionless.}
\label{modes}
\end{figure}

Angular order also affects the radial mode content. A structured plate can populate excited radial modes from a fundamental input~\cite{Karimi}, and conversion to zero winding has been used for spatial sorting~\cite{Sorting}. In the present case refraction and pair loss reshape the transmitted envelopes. For incident unit winding, the same converted radial profile has about 9\% of its norm outside the lowest LG radial mode for $-1\to+1$, compared with 38\% for $+1\to+3$ [\fig{modes}(a)]. The lowest LG mode of order three is concentrated farther from the axis than that of order one. The different expansion weights thus reflect the radial basis appropriate to each output, even at identical total conversion.

For a transverse-momentum disk of dimensionless radius $Q=K_{\max}w_\gamma$, the collected conversion probability is $B_{\col}=\int_0^{K_{\max}} K\,\dd K\,|\widetilde v_{\ell+2\lambda}|^2$. At $Q=1$ the zero-order channel collects 1.73\% of the incident photons, exceeding the retained signal in the same cone by a factor of 2.47. The corresponding fourth-order yield is only $3.45\times10^{-7}$ per incident photon [\fig{modes}(b)]. Increasing $Q$ to 2 admits about three quarters of the converted zero-order photons, but the retained branch then dominates the counts (Table~\ref{budget}). The narrow cone favors one helicity through diffraction, with the absolute yields set by the radial profiles emerging from the pulse.

Angular selection distinguishes the two intensities. To recover their relative phase, the analyzer compensates the difference in winding and polarization while preserving the radial coordinate in each path. The interference then measures the complex overlap
\begin{equation}
 H=\int_0^\infty r\,\dd r\,u(r)v^*(r).
 \label{coherence}
\end{equation}
We include the minus sign of the azimuthal pump in $v$ from here on. For the radial pulse, multiplication of the two amplitudes in \eq{branches} gives
\begin{equation}
 X+\ii Y\equiv 2H=\av{e^{-\Sigma}\big(\sinh d+\ii\sin\delta\big)} .
 \label{xy}
\end{equation}
At the exit, $X$ is half the difference of the eigenstate transmissions averaged over the incident density. The weight of $\sin\delta$ in $Y$ is the geometric mean of the two local intensity transmissions. To separate the two effects, set $d=0$ and write $\Phi=(\Phi_1+\Phi_2)/2$. The resulting envelopes are
\begin{equation}
 \begin{pmatrix}u\\v\end{pmatrix}_{\rm c}
 = f_\ell e^{\ii\Phi-\Sigma/2}
 \begin{pmatrix}\cos(\delta/2)\\-\ii\sin(\delta/2)\end{pmatrix}.
 \label{quadrature}
\end{equation}
The common phase cancels from $uv^*$. Wherever both fields are nonzero they differ in phase by $\pm\pi/2$, so the in-phase component $\Xc$ vanishes at every radius in this control. Unequal attenuation produces an in-phase amplitude. At fixed $\Sigma$ and $\delta$, $X$ is linear in small $d$ to leading order, whereas the change in $B$ starts at order $d^2$ [\eq{decomp}]. Interference thus retains the sign of a small transmission imbalance even when its effect on conversion is weak.

Whether this separation survives propagation to the detector depends on the angular orders. In free space the radial propagation operator for order $j$ at distance $z$ from the exit is
\begin{equation}
 U_j(z)=\exp\left[\frac{\ii z}{2k_\gamma}
 \left(\partial_r^2+r^{-1}\partial_r-j^2/r^2\right)\right].
 \label{prop}
\end{equation}
The overlap at the detector is $H(z)=\langle v|U_{\ell+2\lambda}^\dagger U_\ell|u\rangle$ in terms of the exit fields. For $\ell=-\lambda$ the two orders have the same magnitude and hence the same unitary radial propagator. Full collection then preserves the complex overlap of any two radial envelopes, even when their shapes differ. In an LG basis the Gouy phase depends on $2p+|j|+1$, where $p$ is the radial index~\cite{Cardano,Sanchez}. Each common radial order acquires the same phase in the two branches, and orthogonality removes the cross terms between different radial orders upon integration. Locally, those cross terms can still change the polarization pattern~\cite{Milione,Cardano}.

For unequal absolute orders, the centrifugal terms in \eq{prop} generate a relative phase during free propagation. Its effect on the overlap is already present in the initial slope,
\begin{equation}
 \left.\frac{\dd H}{\dd z}\right|_{0}
 =\frac{\ii[(\ell+2\lambda)^2-\ell^2]}{2k_\gamma}
   \int_0^\infty \frac{\dd r}{r}\,u v^* .
 \label{slopeH}
\end{equation}
For regular localized fields the common radial derivatives cancel by integration by parts. The remaining $1/r$ weight makes the slope particularly sensitive to the field near the axis. In the equal-attenuation control of \eq{quadrature}, $uv^*$ is imaginary, so diffraction initially changes only the real part of $H$. A nonzero in-phase signal can therefore arise in the absence of differential absorption.

\begin{figure}[tbp]
\centering
\includegraphics[width=.99\linewidth]{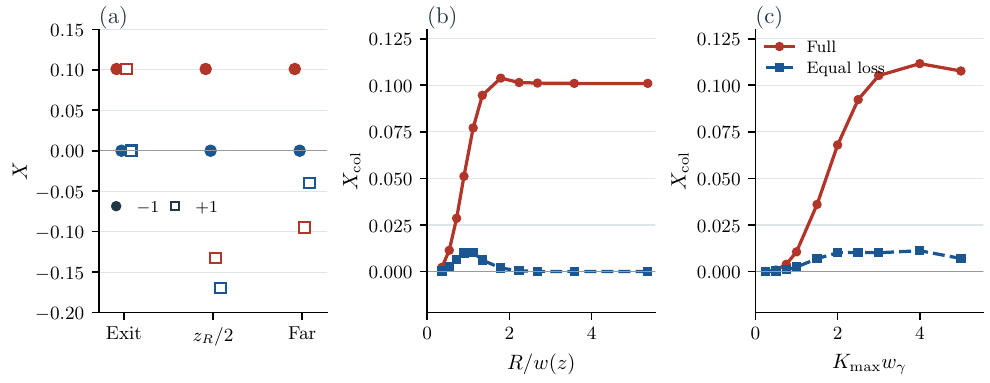}
\caption{Propagation and collection of the in-phase component. Red denotes the full response and blue the equal-attenuation control with dispersion retained. (a) Filled circles and open squares label incident $\ell=-1$ and $+1$, respectively. The three measurements use complete collection at exit, after $z_R/2$ of free propagation and in the transverse Fourier plane. Points are displaced horizontally for clarity. (b) Spatial aperture at $z_R/2$ for $\ell=-1$, with $w(z)=w_\gamma\sqrt{1+(z/z_R)^2}$. (c) Angular aperture for the same input. All differences are per incident photon.}
\label{protection}
\end{figure}

For $+1\to+3$ this effect is strong enough to reverse the sign of the measured signal. At half a Rayleigh length the equal-attenuation calculation gives $\Xc=-0.170$, and the full $X$ has changed from $+0.101$ to $-0.132$ [\fig{protection}(a)]. Even in the far field the two Hankel transforms differ, leaving $\Xc\simeq-0.040$. For $-1\to+1$, by contrast, the full-aperture values $X=0.101$ and $\Xc=0$ are independent of distance. The choice of incident winding thus controls the sensitivity to propagation at fixed conversion yield.

A finite aperture replaces the full radial overlap with an aperture-weighted overlap. At the exit any common intensity weighting preserves the equal-attenuation null because $uv^*$ is imaginary pointwise. After propagation, positive and negative contributions to its real part can occur at different radii. For matched absolute orders they cancel under complete collection, but a finite pupil can favor one sign. At $z_R/2$, a stop of radius $3w(z)$ already gives $|\Xc|\simeq3\times10^{-5}$ [\fig{protection}(b)]. A far-field cut at $Q=1$ instead leaves a control signal about 23\% of the full signal in the same cone [\fig{protection}(c)]. A spatial stop at finite distance and an angular cut select different parts of the field. The near-axis intensity enhancement of the zero-order channel therefore gives no general criterion for collecting the coherence.

The magnitude of the overlap also measures how much information about helicity remains in the radial profile. Even in a lossless pulse, variation of the retardance across the beam makes the two envelopes distinguishable. With absorption included, $|H|/\sqrt{AB}=0.945$ at the reference point. Tracing over radius for a surviving $-1\to+1$ photon gives a purity of 0.983 and a concurrence of 0.525 in the helicity--OAM subspace. These quantities describe single-photon spin--orbit nonseparability~\cite{Hybrid,Boyd,McLaren} and depend on the radial information retained by the measurement. Appendix~\ref{ap:modes} compares the radial trace with coherent projection onto a specified mode.

\section{Phase-sensitive tests of the complex response}\label{sec:tests}

For the centered, axially symmetric geometry of \eq{branches}, the off-diagonal element of the local polarization matrix in the helicity basis is proportional to $uv^*e^{-2\ii\lambda\phi}$. Its real and imaginary parts determine the two linear Stokes components in a fixed laboratory frame. Azimuthal integration cancels both. For $\lambda=+1$ the surviving flux and the circular Stokes difference per incident photon are $S$ and $A-B$, respectively. With absolute flux normalization, an integrating polarimeter can thus determine the conversion probability and the attenuation-weighted cosine of the retardance. The normalized circular Stokes parameter alone gives $(A-B)/S=1-2B/S$, which fixes only the flipped fraction among survivors. Recovering the signed transmission imbalance and the complementary sine moment requires resolving the second azimuthal harmonic.

\begin{figure}[tbp]
\centering
\includegraphics[width=.99\linewidth]{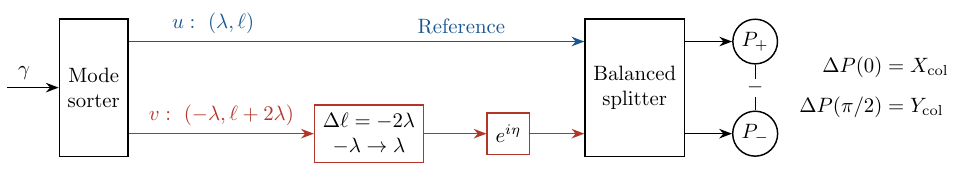}
\caption{Coherent measurement in the basis (helicity, winding). The sorter routes the retained and flipped modes into separate paths. The lower path compensates the winding and helicity change and acquires phase $\eta$. The balanced splitter forms the sum and difference of the two collected fields, each divided by $\sqrt{2}$. The port probabilities refer to incident photons. The settings on the right are measured in separate exposures. The diagram specifies a mode transformation, independent of its physical implementation.}
\label{receiver}
\end{figure}

The analyzer in \fig{receiver} separates the two angular orders coherently. It shifts the converted winding by $-2\lambda$ and rotates the polarization into that of the retained branch. Recombining the paths then removes the angular factor in the off-diagonal element. The radial envelopes retain their individual shapes and interfere according to their overlap.

Let the two collected fields interfere as $(u\pm e^{\ii\eta}v)/\sqrt2$ after mode compensation. Here $u,v$ include propagation and aperture transmission. For a balanced, lossless analyzer the two port probabilities are
\begin{equation}
 P_\pm(\eta)=\tfrac12\left[S_{\col}\pm
       (X_{\col}\cos\eta+Y_{\col}\sin\eta)\right],
 \label{ports}
\end{equation}
where $\eta$ is the applied phase and $X_{\col}+\ii Y_{\col}=2H_{\col}$ for the collected fields. The port difference per incident photon $\Delta P=P_+-P_-$ at $\eta=0$ and $\pi/2$ gives $X_{\col}$ and $Y_{\col}$, respectively. We omit the collection subscript for complete acceptance. For the radial pump and $\ell=-1$ the reference values are $X=0.101$ and $Y=0.200$ per incident photon. Setting both depths to their mean preserves $Y$ and removes $X$ at the exit. This comparison requires equal incident flux, since the control and the physical pulse transmit different fractions of the probe.

For a centered radial pump at $\eta=0$, the splitter recombines the sum and difference in \eq{branches} into the two amplitudes $f_\ell t_1/\sqrt{2}$ and $f_\ell t_2/\sqrt{2}$, up to a common angular factor at the exit. Thus the two ports resolve the linear eigenresponses even though the eigenaxes rotate across the beam. With complete collection and calibrated, radius-preserving compensation, the four measured quantities obey
\begin{align}
 S\pm X &= \av{\exp[-(\Sigma\mp d)]}, \label{invertloss}\\
 S-2B+\ii Y &= \av{e^{-\Sigma+\ii\delta}}. \label{invertphase}
\end{align}
These relations hold at the exit and, for $\ell=-\lambda$, after free propagation. The two signs in \eq{invertloss} give the mean intensity transmissions of eigenpolarizations 1 and 2, respectively. For an incident packet prepared locally along either eigenaxis with the same radial density, the pair probabilities inferred from transmission are therefore
\begin{align}
 P_{{\rm pair},1}&=1-S-X,\label{pairone}\\
 P_{{\rm pair},2}&=1-S+X.\label{pairtwo}
\end{align}
These probabilities refer to entire eigenpolarized packets. In the circular probe each eigenpolarization carries half the incident flux, so the actual zero-phase port probabilities are half the corresponding transmissions. The reconstruction requires absolute normalization and complete collection of the two modes. Losses at the aperture would otherwise be counted as pair creation.

The optical theorem relates these inferred probabilities to the inelastic channel. Integrating the local rate in \eq{rate} with the survival factor in \eq{depletion} and then averaging over the incident density gives Eqs.~(\ref{pairone}) and (\ref{pairtwo}). At the reference energy the mean eigenstate transmissions are 0.528 and 0.326. Half their difference is $X$, and their mean is $S$. Reconstructing the corresponding losses from the same two observables adds no independent information. A separate measurement of pair creation for the two eigenpolarized inputs would test the prediction independently.

The local, polarization-resolved nonlinear Breit--Wheeler rates determine the attenuation along each ray in \eq{invertphase}. An integrated pair yield alone cannot specify this spatial weight, and the rates at a single energy leave the retardance undetermined. The helicity populations give the real part of the complex moment in \eq{invertphase}, while the second interferometer setting gives its imaginary part. Radial variations of the retardance can reduce the magnitude of the moment and shift its argument away from the mean retardance. Once the field and probe are specified, the same polarization operator predicts both moments across the spectrum.

\begin{figure}[tbp]
\centering
\includegraphics[width=.97\linewidth]{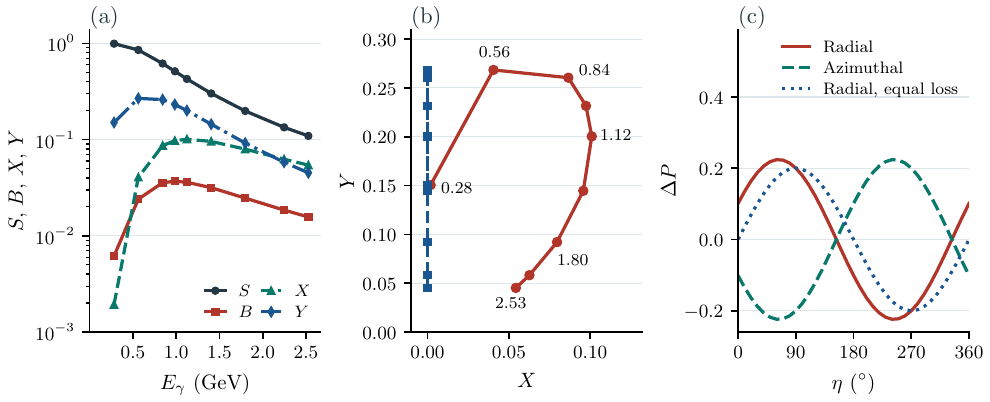}
\caption{Joint test for $\ell=-1$, $\lambda=+1$ and full collection. (a) Survival $S$, absolute conversion $B$ and port differences $X,Y$ per incident photon for the radial pump. (b) The same quadratures in the $X,Y$ plane, with selected energies in GeV. Squares at $X=0$ give the equal-attenuation control. Segments in (a) and (b) connect direct samples. (c) Difference versus analyzer phase at 1.12324 GeV. Interchanging radial and azimuthal polarization reverses the signed signal.}
\label{trajectory}
\end{figure}

The different energy dependences of birefringence and dichroism become particularly clear on opposite sides of the conversion maximum [\fig{trajectory}(a) and (b)]. At 0.562 and 1.797 GeV, $B$ is nearly the same (0.0241 and 0.0247), yet $X$ nearly doubles from 0.041 to 0.080 while $Y$ falls from 0.268 to 0.092. At the higher energy the two eigenpolarizations differ more in transmission even though fewer photons survive. The stronger attenuation also reduces the contribution of the most strongly retarded rays to the sine moment. Conversion alone obscures this redistribution between phase delay and differential loss.

On switching from the radial to the azimuthal pulse the sign of the converted amplitude reverses [\fig{trajectory}(c)]. The half-difference
\begin{equation}
 D(\eta)=\tfrac12\big[\Delta P_{\rm rad}(\eta)-\Delta P_{\rm azi}(\eta)\big]
 \label{dd}
\end{equation}
removes stable contributions proportional to the separate path populations, including those from detector imbalance and coherent crosstalk. In the passive analyzer of Appendix~\ref{ap:ports}, pump reversal reduces the equal-attenuation signal relative to the full signal from 31\% to 3.7\%. The cancellation relies on reproducible pulse profiles. Reduced visibility and phase errors affect the interference itself and persist in the difference.

\begin{figure}[tbp]
\centering
\includegraphics[width=.99\linewidth]{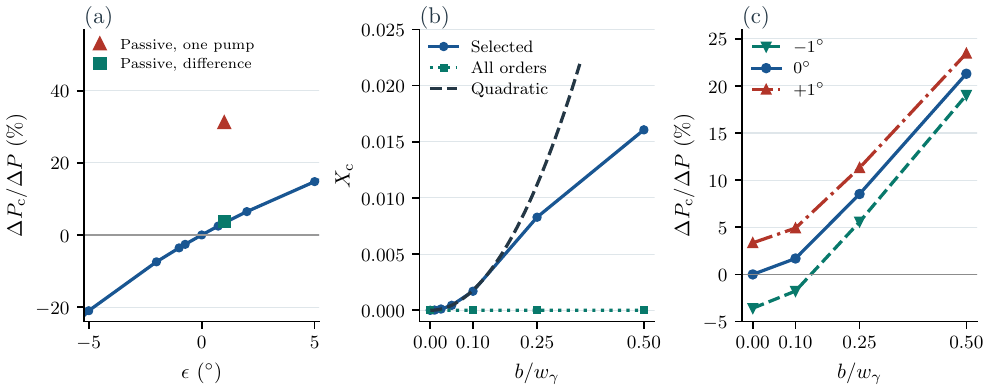}
\caption{Leakage into the in-phase signal at the reference energy. (a) Signed ratio of the equal-attenuation to the full port difference for a centered probe. The line includes only phase error. At $+1^\circ$ the triangle and square include the imperfections of Appendix~\ref{ap:ports}, before and after pump differencing. (b) In-phase difference $\Xc$ per incident photon at zero phase error, with either the nominal $(-1,+1)$ pair selected or all orders included after winding compensation. The dashed curve gives the small-offset limit of \eq{shift}. (c) Signed ratio for the selected pair at the indicated offsets and phase errors. Panels (a) and (c) give percentages.}
\label{bias}
\end{figure}

At the nominal in-phase setting, a phase error $\epsilon$ gives $\Delta P=X\cos\epsilon+Y\sin\epsilon$. The equal-attenuation control gives $\Delta P_{\rm c}=Y\sin\epsilon$. Since $Y/X\simeq2$ at the reference energy, even a small phase error can mimic differential absorption. For small negative $\epsilon$ the leakage also reduces the denominator of the ratio $\Delta P_{\rm c}/\Delta P$ [\fig{bias}(a)].

For a centered probe with full collection of the $-1\to+1$ pair and phase error alone, keeping $|\Delta P_{\rm c}/\Delta P|$ below 5\% for either sign requires $|\tan\epsilon|<X/(21Y)$ near zero, or about $1.37^\circ$. The equal-attenuation control is a theoretical reference. Calibration against a lower-energy beam must account for its residual dichroism. Even at 0.281 GeV the intrinsic angle $\arctan(X/Y)=0.734^\circ$ is more than half this tolerance. Nulling the low-energy difference would therefore introduce a negative phase bias if the same setting were applied at the reference energy.

A transverse displacement $\mathbf b$ of the pump can mix the quadratures even at the exit, before diffraction or aperture selection. The two beams remain counterpropagating, with parallel, displaced axes. Such shifts affect vacuum diffraction~\cite{Offset} and differ from a tilt of the collision axis~\cite{LiaoOff}. Off-axis injection can also mix angular orders for charged vortex packets in wakefields~\cite{LiuPacket}. Here the sorter selects the nominal orders about the probe axis. At fixed probe radius the displaced field gives an azimuthally varying common phase. Projection averages each amplitude separately over azimuth, with different weights set by the local retardance. The common phase can consequently enter the relative phase of the projected modes.

For $\ell=-1$, use the dimensionless radius $\tilde r=r/w_\gamma$ and offset $a=b/w_\gamma$, where $b=|\mathbf b|$. Primes denote derivatives with respect to $\tilde r$. For the displaced equal-attenuation profile, projection onto the nominal pair at exit gives
\begin{equation}
 X_{{\rm c},{\rm sel}}=
 \frac{a^2}{2}\av{e^{-\Sigma}\Phi'(\tilde r)\delta'(\tilde r)}+O(a^4),
 \label{shift}
\end{equation}
where the average uses the centered incident density. The coefficient of $a^2$ is 0.179 for the reference pulse. At $a=0.25$ the quadratic approximation already overestimates the signal by about 35\%, so the combined error calculation uses the full angular projection. Holding the common phase spatially constant removes this contribution. If the analyzer compensates the winding and sums over all angular orders, the two amplitudes enter a local product before angular integration. The common phase then cancels and reflection symmetry restores the in-phase null at exit (Appendix~\ref{ap:ports}).

The leakage is even in displacement and changes sign with the converted amplitude under pump reversal. It therefore survives both centered position jitter and pump differencing. Full collection after propagation preserves this spurious overlap for the selected pair just as it preserves the dichroic signal. The phase and displacement errors can reinforce or partly cancel each other [\fig{bias}(c)]. At $b/w_\gamma=0.10$, for example, a $+1^\circ$ bias increases the control fraction from 1.7\% to 4.9\%, nearly exhausting the 5\% allowance.

A loss of transverse coherence can reduce the selected signal without changing the local intensity. For a Gaussian distribution of transverse wave-vector shifts with rms $\sigma_q$ per axis, the incident density matrix acquires the factor $\exp[-\sigma_q^2|\mathbf r-\mathbf r'|^2/2]$. Projection onto the nominal pair then weights the local overlap by the ensemble average of $J_0^2(q_\perp r)$, equal to $e^{-s_q}I_0(s_q)$ with $s_q=\sigma_q^2r^2$. At $\sigma_q w_\gamma=1$ this reduces the selected $X$ by nearly half. An equal incoherent mixture of the two incident unit windings leaves $B$ unchanged, yet the opposite signs of the propagated signals in \fig{protection}(a) lead to substantial cancellation at $z_R/2$. Selecting the matched pair recovers its contrast at half the flux.

For energy-diagonal propagation and detection the spectral average acts on the unnormalized probabilities and coherences. A Gaussian rms bandwidth of 5\% has little effect on the integrated conversion yield at the reference energy. A 25-fs delay shifts the collision along the focus and likewise has little effect on conversion in this pulse. A frequency-dependent analyzer phase, however, rotates the quadratures before averaging and must be included in \eq{ports} at each energy.

The measurement required depends on the angular content of the transmitted beam. For a centered two-mode state, a spatially resolving polarimeter could recover $X$ and $Y$ from the second azimuthal harmonic of the linear Stokes components at the exit, given absolute flux normalization, a calibrated polarization basis and a known image center. When other orders are present, the same harmonic sums coherences of all pairs separated by two units of winding. The sorter in \fig{receiver} isolates one pair. Whereas homodyne detection of optical vacuum scattering can use a separate local oscillator~\cite{Pohle}, here the retained branch supplies a phase reference at the probe energy.

\begin{table}[tbp]
\caption{Probability budget at 1.12324 GeV per incident photon. The first four rows use full collection of the matched pair, the nominal in-phase setting and either ideal optics or the passive transfer of Appendix~\ref{ap:ports}. The last two rows resolve the flipped and retained helicities for incident $\ell=-2$ in a disk of radius $K_{\max}$, with $Q=K_{\max}w_\gamma$. Rejected survivors have weight $S-S_{\col}$. Further experimental backgrounds are excluded.}
\label{budget}
\centering
\begin{tabular}{lccccc}
\toprule
Measurement & $S$ & $S_{\col}$ & Analyzer loss & $P_+$ or $B_{\col}$ & $P_-$ or $A_{\col}$\\
\midrule
Ideal radial &0.42740&0.42740&0&0.26420&0.16320\\
Ideal azimuthal &0.42740&0.42740&0&0.16320&0.26420\\
Passive radial &0.42740&0.42740&0.02904&0.26036&0.13801\\
Passive azimuthal &0.42740&0.42740&0.03374&0.17097&0.22269\\
Disk $Q=1$ &0.42156&0.02437&0&0.01734&0.00703\\
Disk $Q=2$ &0.42156&0.16878&0&0.02704&0.14174\\
\bottomrule
\end{tabular}
\end{table}

Table~\ref{budget} distinguishes loss in the pulse from rejection by the aperture and losses in the analyzer. With equal exposures of the two pumps and independent Poisson counts, an ideal five-standard-deviation separation of $D(0)$ from zero requires about $1.05\times10^3$ incident photons. The passive analyzer requires about $1.41\times10^3$ to separate the full signal from its predicted equal-attenuation residual (Appendix~\ref{ap:ports}). These estimates assume a known incident flux in the specified mode and collision geometry, calibrated transfer and negligible additional backgrounds. Only a fraction of source photons will occupy the required mode and overlap the pulse. Additional detection losses further increase the source requirement.

The three measurements impose different experimental demands. Measuring survival and absolute helicity conversion requires broad angular acceptance and a known incident flux. Resolving the zero-order peak tests the predicted angular redistribution but requires angular resolution on the scale of $2.3\times10^{-10}$ rad for $Q=2$. Interference further requires a coherent GeV probe of known modal content, reproducible vector pulses and calibrated compensation of helicity, winding and relative phase.

Calculations for rotating electron beams predict cylindrical polarization patterns in the emitted gamma rays~\cite{HybridGamma}. Peak powers near 10 PW and intense radially polarized pulses have been demonstrated separately~\cite{ELI,Vector}. Laser collisions with high-energy photons~\cite{E144}, evidence for sub-MeV vortex gamma rays~\cite{Wei} and proposals to probe vortex structure by nuclear resonance fluorescence~\cite{ChenNRF} address complementary aspects of the measurement. Establishing coherence between specified angular modes at GeV energies remains a separate experimental challenge. The energy dependence of photon loss and conversion offers a test of the same QED response without requiring coherent mode analysis.

\section{Conclusions}\label{sec:end}

The rotation of the polarization eigenaxes across a focused vector pulse gives the vacuum response a definite angular structure. For a circularly polarized vortex photon centered on the axis of a radial or azimuthal pulse, the change of helicity is accompanied by a change of two units in orbital angular momentum. The complex amplitudes of the outgoing modes are governed by the polarization-dependent phase shifts and attenuation accumulated along each ray. In this axially symmetric geometry the linear Stokes components in the laboratory frame integrate to zero over azimuth, yet the coherence between the two modes retains both the sign of the transmission imbalance and information about the birefringent phase.

The optical theorem connects the imbalance to the polarization dependence of nonlinear Breit--Wheeler pair creation. At fixed mean optical depth and retardance, a small difference in optical depths contributes quadratically to the conversion probability and linearly to the in-phase interference signal. The distinction arises because unequal attenuation generates a field component in phase with the retained amplitude, whereas retardance alone produces a component in quadrature. For the reference pulse, differential absorption accounts for about one fifth of the conversion probability at 1.12 GeV. The two eigenstate transmissions differ by about 0.20, a difference accessible through interference with the retained mode.

The energy dependence of the yield reflects how the photon samples the pulse. The rays with the largest retardance also suffer the strongest depletion. As the energy increases, the balance shifts toward less strongly illuminated parts of the packet. For unit winding in the reference geometry the helicity-flip probability per incident photon peaks at 3.69\% near 0.984 GeV, well below the energy of the lossless maximum. On opposite sides of this peak nearly equal yields can conceal markedly different phase shifts and losses.

At fixed incident density the azimuthal phase drops out of the local yield. Its winding nevertheless determines which angular modes carry the interference to the detector. For positive incident helicity and winding $-1$, the outgoing orders are $-1$ and $+1$. Although their radial envelopes generally differ, the two modes evolve under the same radial propagation operator. Their overlap is consequently preserved under free propagation with complete collection. For incident winding $+1$ the orders are $+1$ and $+3$, and differential diffraction can reverse the sign of the in-phase signal without any change in the vacuum response. Even for equal absolute orders a finite aperture can disrupt the cancellation between different radii after propagation. A transverse displacement acts earlier, allowing gradients of the common refractive phase to affect the projection onto the two nominal orders at the pulse exit.

Choosing the incident winding opposite to the helicity makes the dichroism-sensitive interference quadrature invariant under free propagation with complete collection. For a centered probe with $\ell=-\lambda$, the two port differences per incident photon complement the survival and conversion spectra. With a calibrated phase reference and radius-preserving mode compensation, these measurements determine the mean transmissions of both eigenpolarizations and the complex, attenuation-weighted average of the relative phase factor. Measuring their joint energy dependence would test how the same QED polarization operator accounts for both refraction of the surviving photons and loss to pairs.

\section*{AI Use Disclosure}
During the preparation of this manuscript, the authors used GPT-6.3 Astra (OpenAI) and Gemini 4 Neon (Google) as assistive tools for derivation checks, numerical and plotting code development, literature search, and language editing. All derivations, numerical implementations, cited references, and final text were reviewed and validated by the authors against benchmark comparisons and convergence tests. The authors take full responsibility for the content of the manuscript.

\appendix

\section{Polarization eigenvalues, pair cut and locality}\label{ap:kernel}

In a crossed field the phase of the electron loop is cubic in the scaled vertex separation. Using a positive argument $\rho$ and the outgoing-wave prescription, the scalar function entering the transverse eigenvalues~\cite{Bragin,Meuren} is
\begin{equation}
 \mathcal F(\rho)=\ii\int_0^\infty\dd t\,e^{-\ii(\rho t+t^3/3)}
             =\pi[\mathrm{Gi}(\rho)+\ii\mathrm{Ai}(\rho)] .
\end{equation}
The transverse projections of the spinor loop give the weights $c_i(\mathcal W)$ in \eq{kernel}. The common term proportional to $\mathcal W$ cancels in the splitting, leaving $-\int_{-1}^1\dd \nu\,\mathcal F'(\rho)/\rho$ for $\mu_2-\mu_1$. At large $\rho$, $\pi\mathrm{Gi}'(\rho)\sim-\rho^{-2}(1+8\rho^{-3}+\cdots)$. The leading real term is therefore $\chi^2\int_{-1}^{1} c_i(\mathcal W)\dd \nu/(3\mathcal W^2)$, giving $4\chi^2/45$ and $7\chi^2/45$. The exponentially small imaginary part is dominated by $\nu=0$, where the Airy exponent $2\mathcal W/(3\chi)$ is minimal. Gaussian integration about this point gives $\mathrm{Im}\,\mu_{1,2}\sim(1,2)(\pi/8)\sqrt{3/2}\,\chi e^{-8/(3\chi)}$.

For large $\chi$ the finite limit of $\mathcal F'(\rho)$ at $\rho=0$ gives
\begin{equation}
 \lim_{\chi\to\infty}\frac{\mu_i}{\chi^{2/3}}
 =-\frac{\mathcal F'(0)}{3}\int_{-1}^1\dd \nu\,\frac{c_i(\mathcal W)}{\mathcal W^{2/3}} .
\end{equation}
The endpoint weight grows only as $(1-|\nu|)^{-1/3}$. Both projections thus have the same asymptotic power in the one-loop constant crossed field. At fixed field this contribution to the local rate scales as $E_\gamma^{-1/3}$. Extrapolation to arbitrary energy in a finite pulse would also require control of the formation interval and of higher orders.

For a photon in eigenstate $i$ let $s$ be the electron light-front momentum fraction in the pair, $\mathcal W_s=[s(1-s)]^{-1}$ and $\rho_s=(\mathcal W_s/\chi)^{2/3}$. Summing the spins in the local pair spectrum~\cite{Seipt} gives
\begin{equation}
 2\frac{\dd L_i}{\dd\varphi}
 =\frac{\alpha m_e^2}{k_L\cdot q}\int_0^1\dd s\,
 \left[\mathrm{Ai}_1(\rho_s)-(\mathcal W_s-b_i)
 \frac{\mathrm{Ai}'(\rho_s)}{\rho_s}\right],
 \quad (b_1,b_2)=(3,1).
 \label{cut}
\end{equation}
Here $\mathrm{Ai}_1(\rho)=\int_\rho^\infty\mathrm{Ai}(t)\dd t$. The plus sign of this term and the axis assignment can be checked without evaluating the oscillatory loop integral. Setting $\nu=2s-1$ and exploiting evenness replaces $\int_0^1\dd s$ by $\int_0^1\dd \nu$ with $\mathcal W_s=\mathcal W$. Since $\nu \rho'/\rho=(\mathcal W-4)/3$ and $\mathrm{Ai}''(\rho)=\rho\mathrm{Ai}(\rho)$, two integrations by parts give
\begin{equation}
\begin{aligned}
 \int_0^1\dd \nu\,\mathrm{Ai}_1(\rho)
 &=\int_0^1\dd \nu\,\nu \rho'\mathrm{Ai}(\rho)
 =\int_0^1\dd \nu\,\frac{\nu}{\rho}\frac{\dd\mathrm{Ai}'(\rho)}{\dd \nu}\\
 &=\int_0^1\dd \nu\,\frac{\mathcal W-7}{3}\frac{\mathrm{Ai}'(\rho)}{\rho}.
\end{aligned}
\end{equation}
The boundary terms vanish by the factor $\nu$ at the origin and Airy decay at the upper end. Adding the second term of \eq{cut} gives the coefficient $-2c_i(\mathcal W)/3$. This reproduces $-\mathrm{Im}\,p_i/(k_L\cdot q)$ with the normalization of \eq{kernel}. Conversion from phase to length now gives \eq{rate}.

For an independent evaluation of \eq{cut}, set $\zeta=2\mathcal W_s/(3\chi)$ and use $-\mathrm{Ai}'(\rho_s)/\rho_s=K_{2/3}(\zeta)/(\pi\sqrt3)$, with $K_\nu$ the modified Bessel function. The integral term becomes
\begin{equation}
 \mathrm{Ai}_1(\rho_s)=\frac{1}{\pi\sqrt3}\int_0^\infty
 \dd t\,\frac{\cosh(t/3)}{\cosh t}e^{-\zeta\cosh t}.
\end{equation}
The pair spectrum is integrated with 224 Gauss--Legendre nodes in $s$ and 112 in $0<t<10$. The independent evaluation of \eq{kernel} uses 192 nodes in $\nu$ and the Airy derivative directly. For both polarizations, the relative difference between the two absorptive results is below $3\times10^{-13}$ at 16 values of $\chi$ from 0.05 to 12. This comparison tests the normalization and axis assignment within the local theory. For the real part we rotate the contour of the conjugate derivative through $\pi/6$ below $\rho=16$ and use the large-$\rho$ expansion above it.

A linearly polarized input at $45^\circ$ to fixed eigenaxes provides a check on the phase convention. The circular Stokes difference $-2\,\mathrm{Im}(a_1a_2^*)=e^{-\Sigma}\sin\delta$ corresponds to $S_1$ in Ref.~\cite{Bragin}. For the 25-fs Gaussian pulse of their Table~I ($\hbar\omega_L=1.55$ eV, $\xi=150$, nominal $\chi=0.25$), we obtain a Stokes difference of 0.092 and a pair probability of $3.1\times10^{-5}$, consistent with the reported precision.

To assess locality in a linearly polarized plane wave we retain the vertex separation in the finite-pulse forward amplitude of Eq.~(34) of Ref.~\cite{Dinu}. For dimensionless potential $\xi f(\varphi)$ with $f=\exp[-(\varphi/\Delta)^2]\cos\varphi$, the mass squared in the phase is $m_e^2[1+\xi^2(\overline{f^2}-\bar f^2)]$, where the averages extend over the vertex interval. The local comparison uses $\chi=\chi_0|f'|$ with $\chi_0=\xi k_L\cdot q/m_e^2$. For $\Delta=8$ the actual maximum is $0.9664\chi_0$. At $\xi=5$ the departure from the LCFA across $\chi_0=0.5,1,2$ is below 0.4\% for the retardance but ranges from 1.4\% to 3.1\% for the perpendicular optical depth. At $\xi=8$ and $\chi_0=1$ the differences are 0.11\% in retardance, 0.78\% in perpendicular depth and 0.89\% in $d$.

For a short separation $\theta_f$ in laser phase, the variance in the effective mass begins with $\theta_f^2 f'^2/12$. This term produces the cubic crossed-field phase. In the constant field $f(\varphi)=\varphi$, rotation of the scaled separation $\xi\theta_f$ through $-\pi/6$ recovers both parts of \eq{kernel} to within $7\times10^{-13}$ in relative terms at $\chi=0.5,1,2,5$.

For the finite pulse we retain the interval averages and endpoint fields. At $\Delta=8$ and $\chi_0=1$, symmetry reduces the midpoint integral to $[0,3.5\Delta]$ with 100 nodes. For $\xi=1.5,2,3,5,8$ the upper limits on $\theta_f$ are $30,26,20,12,7$, respectively, with a cosine-squared taper over the final 15\%. Composite Gauss--Legendre integration uses 16 nodes per panel of width at most $\min\{0.25,\pi\chi_0/[2\xi(1+\xi^2/2)]\}$ and 24 nodes for the interval averages. At $\xi=2,5,8$ we increased the midpoint order to 140, extended the separation range by 35\% and reduced the oscillation-based panel width by a factor of 1.5. At $\xi=8$ the largest relative changes in the real and imaginary parts of the eigenamplitudes were $2.5\times10^{-5}$ and $2.6\times10^{-4}$, respectively. These changes probe the numerical convergence of the nonlocal benchmark.

The direct plane-wave comparisons extend to $\xi=8$. For the focused pulse at $\xi_{\rm eff}\simeq149.5$, the estimated formation phase $\chi^{1/3}/\xi_{\rm eff}$ near the bright ring is about $0.008$ rad, corresponding to $0.5$ nm along the ray. To assess where deviations from crossed-field geometry matter, we weight the region $2|\mathbf B^2-\mathbf E^2|/|\bm{\mathcal E}|^2>0.1$ by the incident density and the local response. This region contributes about 1.5\% of the birefringent weight and 0.13\% of the absorptive weight at the reference energy. Translating these fractions into a model error would require a kernel sensitive to the field invariants and gradients.

The energy scan uses a longitudinal step of 25 nm. Reducing it to 6.25 nm at the reference energy changes $B$ and $S$ by less than $0.06\%$ each and $X$ by about $2\times10^{-6}$ in absolute terms. The displacement calculation uses the finer step. The carrier maximum in Table~\ref{tab:input} is evaluated separately, since it is more sensitive to sampling than the path integrals. At fixed resolution, including diffraction during the collision changes $B$ by less than $10^{-9}$ at the reference point. Midpoint quadrature of the depleted pair rate differs from $1-S$ by less than $4\times10^{-6}$. We obtain the pair probability from the exponential survival law in \eq{depletion}.

\section{Field normalization and propagation of the photon modes}\label{ap:modes}

Let $\mathcal A(\Omega,\kappa)=p_L\exp[-p_L^2/4-(\Omega-\omega_L)^2/(2\sigma_L^2)]$ on the spectral support of \eq{field}. The integrals retain $p_L\le6.5$, $\kappa/\Omega\le0.98$ and $|\Omega-\omega_L|\le4.5\sigma_L$. Each plane wave satisfies $\mathbf k\cdot\mathbf e_L=0$ and $\mathbf k\times\mathbf e_L=\Omega\mathbf b_L$, where $\mathbf b_L$ is its magnetic polarization. Integration of the normal Poynting flux over time and the transverse plane selects equal frequencies and transverse wave vectors. With the frequency measure of \eq{field}, the pulse energy is
\begin{equation}
 U=4\pi|\mathcal N|^2\int_0^\infty\dd\Omega\int\frac{\dd^2k_\perp}{(2\pi)^2}
       \cos\theta\,|\mathcal A|^2|\mathbf e_L|^2 .
 \label{energyNorm}
\end{equation}
The factor $4\pi$ includes two conjugate frequency pairings. The radial and azimuthal vectors have unit norm. For the projected linear vector the azimuthal average of the squared norm is $1-\sin^2\theta/2$. The normalization thus allows the three beams to be compared at identical energy without prescribing a local peak intensity.

For the radial spectrum $\mathbf b_L=-\hat{\mathbf z}\times\hat{\bm\kappa}$. Its electric and magnetic contributions to the effective transverse field add with weights $\cos\theta$ and 1. For azimuthal polarization these weights interchange. Integrating the angular spectrum around the axis gives, for either choice, the same positive-frequency scalar coefficient on $t=z$,
\begin{equation}
 \mathcal E_{\rm ax}^{(+)}(r,z)=
 \ii\mathcal N\int\dd\Omega\int\frac{\kappa\,\dd\kappa}{2\pi}
 (1+\cos\theta)\mathcal A J_1(\kappa r)\,e^{-\ii\Omega(1+\cos\theta)z}.
\end{equation}
It multiplies $\hat{\mathbf r}$ or $\hat{\bm{\phi}}$. The $J_1$ zero at the origin persists in the effective transverse field even when the longitudinal component of the focused beam peaks there. This accounts for the annular sampling in \fig{ring} and for the invariance of each complex eigenvalue under pump interchange.

For $q_z>0$ the invariant one-photon measure is $\dd E_\gamma\,\dd^2q_\perp/[(2\pi)^3 2q_z]$. With a unitary transverse Fourier transform of the waist profile, denoted by $\widetilde\psi_\ell$, the scalar momentum amplitude is
\begin{equation}
 F_\ell(\mathbf q)=(2\pi)^{3/2}\sqrt{2q_z}\,g(E_\gamma)\,
 \widetilde\psi_\ell(\mathbf q_\perp;E_\gamma).
\end{equation}
The spectral weight $|g|^2$ integrates to unity, and each transverse distribution is normalized on $q_\perp<E_\gamma$ at its own energy. The helicity vector $e^{\ii\lambda\phi_q}R_z(\phi_q)R_y(\theta_q)\mathbf e_\lambda$ tends to $\mathbf e_\lambda$ on axis. Under axial rotations the additional phase contributes $\lambda$ to the total projection. A detector that sums intensities over energy loses the spectral phase, whereas coherent projection onto a specified output pulse can retain it.

The factor $\sqrt{2q_z}$ cancels the Jacobian from $q_z$ to $E_\gamma$, so the radial average requires no additional flux weight. Although the fixed-axis spin components can carry different orbital harmonics, their total axial projection is $m=\ell+\lambda$. Equation~(\ref{branches}) keeps the leading transverse components in the paraxial limit.

For an exit profile $g_j$ with angular factor $e^{\ii j\phi}/\sqrt{2\pi}$ the propagated radial profile is
\begin{equation}
 g_j(r,z)=\ii^{|j|}\int_0^\infty K\,\dd K\,
 J_{|j|}(Kr)\,e^{-\ii K^2 z/(2k_\gamma)}\,\widetilde g_j(K).
 \label{return}
\end{equation}
Equations~(\ref{hankel}) and (\ref{return}) use the same Fourier phase convention. A circular aperture in a propagation plane limits the range of $r$, whereas an angular stop limits the range of $K$. For equal absolute orders, subsequent free propagation preserves the overlap of the transmitted angular components. This partial overlap can differ in phase from the full one because the common phase in \eq{quadrature} varies with radius inside each Fourier integral.

For angular order $j$ and nonnegative radial index $p$, the real LG basis at the waist uses $\zeta_{\rm LG}=2\tilde r^2$ and associated Laguerre polynomials $L_p^{|j|}$,
\begin{equation}
 R_{pj}(r)=\frac{2}{w_\gamma}\sqrt{\frac{p!}{(p+|j|)!}}\,
   \zeta_{\rm LG}^{|j|/2}e^{-\zeta_{\rm LG}/2}L_p^{|j|}(\zeta_{\rm LG}).
\end{equation}
Writing $u=\sum_p u_p R_{p\ell}$ and $v=\sum_p v_p R_{p,\ell+2\lambda}$, the overlap at equal radius weights $u_p v_{p'}^*$ by the radial scalar product of the two basis functions. A receiver that pairs equal indices instead measures $\sum_p u_p v_p^*$. The two prescriptions agree for equal absolute orders. For $+1\to+3$ they give distinct phases, with $H\simeq0.0505+0.1002\ii$ at equal radius and $0.0604+0.0759\ii$ at equal index. Coherent projection onto $p=0$ in both arms selects only $u_0 v_0^*$ and discards the other modes. Even for $-1\to+1$, this changes both the overlap and the transmission, which falls to 0.388 per incident photon.

On tracing the radial coordinate, the surviving state in the two occupied helicity--OAM products is
\begin{equation}
 \rho_{\rm surv}=\frac1S\begin{pmatrix}A&H\\ H^*&B\end{pmatrix}.
\end{equation}
The purity is $(A^2+B^2+2|H|^2)/S^2$. Embedding the two occupied products in the four-dimensional spin--orbit space gives concurrence $2|H|/S$~\cite{Wootters}. For finite acceptance the entries are $A_{\col},B_{\col},H_{\col}$ and the normalization is $S_{\col}$.

The integrated probabilities follow directly from the radial fields. For LG indices through 25 the largest deficit in the sum of modal probabilities was $9.0\times10^{-4}$, and the largest Hankel normalization residual at exit was $8.6\times10^{-5}$. Doubling the radial grid from 512 points changed the converted amplitude by 0.28\% in relative $L^2$ norm.

\section{Angular projection and detector response}\label{ap:ports}

Choose the displacement direction as the origin of azimuth. In the radial units of \eq{shift}, the pump coordinates of a point on the probe are $R_b e^{\ii\vartheta}={\tilde r} e^{\ii\phi}-a$. Let $h_0=(t_1+t_2)/2$ and $h_2=(t_1-t_2)/2$ for a radial pump and $\lambda=+1$. Selection of the nominal orders replaces the two multipliers by
\begin{equation}
 \bar h_j({\tilde r})=\int_0^{2\pi}\frac{\dd\phi}{2\pi}\,
 h_j(R_b)\,e^{\ii j(\vartheta-\phi)}
 =h_j({\tilde r})+\frac{a^2}{4}\left(h_j''+\frac{h_j'}{\tilde r}-\frac{j^2}{{\tilde r}^2}h_j\right)+O(a^4).
\end{equation}
To obtain this result, act with $\exp(-a\partial_{\tilde x})$ on $h_j({\tilde r})e^{\ii j\phi}$, where $\tilde x={\tilde r}\cos\phi$. The first derivative populates the two adjacent orders,
\begin{equation}
 \partial_{\tilde x}(h_j e^{\ii j\phi})=
 \frac12\sum_{\sigma=\pm1}e^{\ii(j+\sigma)\phi}
 \left(h_j'-\frac{\sigma j}{{\tilde r}}h_j\right).
\end{equation}
Only terms that return to order $j$ survive the angular average. The second derivative contributes half the radial Laplacian $\mathcal D_j=\partial_{\tilde r}^2+{\tilde r}^{-1}\partial_{\tilde r}-j^2/{\tilde r}^2$, and odd derivatives give zero. Projection acts separately on the two fields, so $H_{\rm sel}=\av{\bar h_0\bar h_2^*}$.

For equal loss write $G=e^{\ii\Phi-\Sigma/2}$, $C_\delta=\cos(\delta/2)$ and $S_\delta=\sin(\delta/2)$. Then $h_0=GC_\delta$ and $h_2=-\ii GS_\delta$. At order $a^2$ the real part of their product after projection is governed by
\begin{equation}
\begin{aligned}
 \mathrm{Re}\big[(\mathcal D_0 h_0)h_2^*+h_0(\mathcal D_2 h_2)^*\big]
 &=2\,\mathrm{Im}(G'G^*)\,(C_\delta S_\delta'-C_\delta' S_\delta)\\
 &=e^{-\Sigma}\Phi'\delta'.
\end{aligned}
\end{equation}
Terms involving $\mathcal D_0G$ occur with their conjugates inside an overall factor of $\ii$. Terms involving only real multipliers of $h_0 h_2^*$ are also imaginary. The surviving term requires both a gradient of the mean phase and a gradient of the retardance. Multiplying by $2a^2/4$ gives \eq{shift}. For a small isotropic jitter with component variance $\sigma_b^2$, the leading mean follows by substituting $2\sigma_b^2/w_\gamma^2$ for $a^2$.

If the winding is compensated without sorting, angular integration instead pairs every retained order with the flipped order two units higher. At exit their summed overlap is
\begin{equation}
 H_{\rm all}=\left\langle\int_0^{2\pi}\frac{\dd\phi}{2\pi}
 h_0(R_b)h_2^*(R_b)e^{-2\ii(\vartheta-\phi)}\right\rangle .
\end{equation}
In the equal-attenuation control the product is purely imaginary at each point. The sine of the angular difference is odd under reflection about the displacement axis, leaving $X_{{\rm c},{\rm all}}=0$. This cancellation uses a local product and complete azimuthal coverage. It need not persist after different angular orders have diffracted.

For the passive example in Table~\ref{budget} a unitary mixing with crosstalk amplitude $\beta$ precedes the final splitter,
\begin{equation}
 \binom{u_1}{v_1}=
 \begin{pmatrix}\sqrt{1-|\beta|^2}&-\beta^*\\\beta&\sqrt{1-|\beta|^2}\end{pmatrix}
 \binom{u}{v},\quad \beta=0.02\,e^{\ii\pi/4}.
\end{equation}
Let $A_1,B_1,H_1$ be the two probabilities and overlap after mixing. Imperfect matching in the analyzer reduces the interference amplitude by a factor $\kappa_m=0.90$. The orthogonal component contributes only to the individual path intensities. For splitter intensity transmission $T=0.525$, the probability of detection at the positive port is
\begin{equation}
 P_+=\eta_+\left[TA_1+(1-T)B_1+
 2\kappa_m\sqrt{T(1-T)}\,\mathrm{Re}(e^{-\ii(\eta+\epsilon)}H_1)\right].
\end{equation}
Here $\eta_\pm$ are the detector efficiencies. At the negative port $T$ and $1-T$ are interchanged, the interference term changes sign and $\eta_-$ replaces $\eta_+$. For $(\eta_+,\eta_-)=(0.95,0.90)$ and $\epsilon=1^\circ$, the port probabilities in Table~\ref{budget} obey $P_++P_-+P_{\rm loss}=S_{\col}$, where $P_{\rm loss}$ includes only analyzer and detection losses.

The effect of pump reversal follows from the coherence incident on the splitter. With $a_\beta=\sqrt{1-|\beta|^2}$ the mixing gives
\begin{equation}
 H_1=a_\beta^2 H-(\beta^*)^2 H^*+a_\beta \beta^*(A-B).
\end{equation}
Here $A,B,H$ refer to the collected fields. Pump differencing cancels the population term. The conjugate term and the interference terms in $A_1-B_1$ change sign with $H$ and modify the visibility and phase response even under perfect reversal. Applying the same analyzer to both models gives $D(0)=0.0870$ for the full pulse and 0.00324 for equal attenuation.

With $N/2$ incident photons on average in each pump exposure, the difference of the two port count differences divided by $N$ estimates $D$. Independent Poisson counts give
\begin{equation}
 \mathrm{Var}(\widehat D)=\frac{\sum_{g={\rm rad,azi}}(P_{+,g}+P_{-,g})}{2N}.
\end{equation}
For a fixed reference prediction $D_0$, the counting significance is $|D-D_0|/\sqrt{\mathrm{Var}(\widehat D)}$. Uncertainties in a measured reference and in the flux require their own variances. Near the ideal in-phase setting a common rms calibration uncertainty $\sigma_\epsilon$ in radians gives a systematic scale $|Y|\sigma_\epsilon$, independent of $N$.

For a nominal significance $n_\sigma$ relative to the fixed prediction $D_0$, the required mean incident count is
\begin{equation}
 N=\frac{n_\sigma^2}{2|D-D_0|^2}
   \sum_{g={\rm rad,azi}}(P_{+,g}+P_{-,g}).
\end{equation}
This expression uses the variance evaluated at the signal, with the incident normalization known. If only a fraction of produced photons occupy the specified input and overlap the pulse, the required source yield increases by the inverse of that fraction. A background subtracted from the mean still contributes its shot noise.

% Keep the language note in parentheses with the APS bibliography style.
\ExplSyntaxOn
\cs_set:Npn \bibinfo #1#2 { \str_if_eq:nnTF {#1}{note}{(#2)}{#2} }
\ExplSyntaxOff
\bibliography{refs}

%apsrev4-2.bst 2019-01-14 (MD) hand-edited version of apsrev4-1.bst
%Control: key (0)
%Control: author (8) initials jnrlst
%Control: editor formatted (1) identically to author
%Control: production of article title (0) allowed
%Control: page (0) single
%Control: year (1) truncated
%Control: production of eprint (0) enabled
\begin{thebibliography}{61}%
\makeatletter
\providecommand \@ifxundefined [1]{%
 \@ifx{#1\undefined}
}%
\providecommand \@ifnum [1]{%
 \ifnum #1\expandafter \@firstoftwo
 \else \expandafter \@secondoftwo
 \fi
}%
\providecommand \@ifx [1]{%
 \ifx #1\expandafter \@firstoftwo
 \else \expandafter \@secondoftwo
 \fi
}%
\providecommand \natexlab [1]{#1}%
\providecommand \enquote  [1]{``#1''}%
\providecommand \bibnamefont  [1]{#1}%
\providecommand \bibfnamefont [1]{#1}%
\providecommand \citenamefont [1]{#1}%
\providecommand \href@noop [0]{\@secondoftwo}%
\providecommand \href [0]{\begingroup \@sanitize@url \@href}%
\providecommand \@href[1]{\@@startlink{#1}\@@href}%
\providecommand \@@href[1]{\endgroup#1\@@endlink}%
\providecommand \@sanitize@url [0]{\catcode `\\12\catcode `\$12\catcode `\&12\catcode `\#12\catcode `\^12\catcode `\_12\catcode `\%12\relax}%
\providecommand \@@startlink[1]{}%
\providecommand \@@endlink[0]{}%
\providecommand \url  [0]{\begingroup\@sanitize@url \@url }%
\providecommand \@url [1]{\endgroup\@href {#1}{\urlprefix }}%
\providecommand \urlprefix  [0]{URL }%
\providecommand \Eprint [0]{\href }%
\providecommand \doibase [0]{https://doi.org/}%
\providecommand \selectlanguage [0]{\@gobble}%
\providecommand \bibinfo  [0]{\@secondoftwo}%
\providecommand \bibfield  [0]{\@secondoftwo}%
\providecommand \translation [1]{[#1]}%
\providecommand \BibitemOpen [0]{}%
\providecommand \bibitemStop [0]{}%
\providecommand \bibitemNoStop [0]{.\EOS\space}%
\providecommand \EOS [0]{\spacefactor3000\relax}%
\providecommand \BibitemShut  [1]{\csname bibitem#1\endcsname}%
\let\auto@bib@innerbib\@empty
%</preamble>
\bibitem [{\citenamefont {Di~Piazza}\ \emph {et~al.}(2012)\citenamefont {Di~Piazza}, \citenamefont {M{\"u}ller}, \citenamefont {Hatsagortsyan},\ and\ \citenamefont {Keitel}}]{Review}%
  \BibitemOpen
  \bibfield  {author} {\bibinfo {author} {\bibfnamefont {A.}~\bibnamefont {Di~Piazza}}, \bibinfo {author} {\bibfnamefont {C.}~\bibnamefont {M{\"u}ller}}, \bibinfo {author} {\bibfnamefont {K.~Z.}\ \bibnamefont {Hatsagortsyan}},\ and\ \bibinfo {author} {\bibfnamefont {C.~H.}\ \bibnamefont {Keitel}},\ }\bibfield  {title} {\bibinfo {title} {{Extremely high-intensity laser interactions with fundamental quantum systems}},\ }\href {https://doi.org/10.1103/RevModPhys.84.1177} {\bibfield  {journal} {\bibinfo  {journal} {Rev. Mod. Phys.}\ }\textbf {\bibinfo {volume} {84}},\ \bibinfo {pages} {1177} (\bibinfo {year} {2012})},\ \Eprint {https://arxiv.org/abs/1111.3886} {arXiv:1111.3886} \BibitemShut {NoStop}%
\bibitem [{\citenamefont {Dinu}\ \emph {et~al.}(2014)\citenamefont {Dinu}, \citenamefont {Heinzl}, \citenamefont {Ilderton}, \citenamefont {Marklund},\ and\ \citenamefont {Torgrimsson}}]{Dinu}%
  \BibitemOpen
  \bibfield  {author} {\bibinfo {author} {\bibfnamefont {V.}~\bibnamefont {Dinu}}, \bibinfo {author} {\bibfnamefont {T.}~\bibnamefont {Heinzl}}, \bibinfo {author} {\bibfnamefont {A.}~\bibnamefont {Ilderton}}, \bibinfo {author} {\bibfnamefont {M.}~\bibnamefont {Marklund}},\ and\ \bibinfo {author} {\bibfnamefont {G.}~\bibnamefont {Torgrimsson}},\ }\bibfield  {title} {\bibinfo {title} {{Vacuum refractive indices and helicity flip in strong-field QED}},\ }\href {https://doi.org/10.1103/PhysRevD.89.125003} {\bibfield  {journal} {\bibinfo  {journal} {Phys. Rev. D}\ }\textbf {\bibinfo {volume} {89}},\ \bibinfo {pages} {125003} (\bibinfo {year} {2014})},\ \Eprint {https://arxiv.org/abs/1312.6419} {arXiv:1312.6419} \BibitemShut {NoStop}%
\bibitem [{\citenamefont {Meuren}\ \emph {et~al.}(2015)\citenamefont {Meuren}, \citenamefont {Hatsagortsyan}, \citenamefont {Keitel},\ and\ \citenamefont {Di~Piazza}}]{Meuren}%
  \BibitemOpen
  \bibfield  {author} {\bibinfo {author} {\bibfnamefont {S.}~\bibnamefont {Meuren}}, \bibinfo {author} {\bibfnamefont {K.~Z.}\ \bibnamefont {Hatsagortsyan}}, \bibinfo {author} {\bibfnamefont {C.~H.}\ \bibnamefont {Keitel}},\ and\ \bibinfo {author} {\bibfnamefont {A.}~\bibnamefont {Di~Piazza}},\ }\bibfield  {title} {\bibinfo {title} {{Polarization-operator approach to pair creation in short laser pulses}},\ }\href {https://doi.org/10.1103/PhysRevD.91.013009} {\bibfield  {journal} {\bibinfo  {journal} {Phys. Rev. D}\ }\textbf {\bibinfo {volume} {91}},\ \bibinfo {pages} {013009} (\bibinfo {year} {2015})},\ \Eprint {https://arxiv.org/abs/1406.7235} {arXiv:1406.7235} \BibitemShut {NoStop}%
\bibitem [{\citenamefont {Bragin}\ \emph {et~al.}(2017)\citenamefont {Bragin}, \citenamefont {Meuren}, \citenamefont {Keitel},\ and\ \citenamefont {Di~Piazza}}]{Bragin}%
  \BibitemOpen
  \bibfield  {author} {\bibinfo {author} {\bibfnamefont {S.}~\bibnamefont {Bragin}}, \bibinfo {author} {\bibfnamefont {S.}~\bibnamefont {Meuren}}, \bibinfo {author} {\bibfnamefont {C.~H.}\ \bibnamefont {Keitel}},\ and\ \bibinfo {author} {\bibfnamefont {A.}~\bibnamefont {Di~Piazza}},\ }\bibfield  {title} {\bibinfo {title} {{High-Energy Vacuum Birefringence and Dichroism in an Ultrastrong Laser Field}},\ }\href {https://doi.org/10.1103/PhysRevLett.119.250403} {\bibfield  {journal} {\bibinfo  {journal} {Phys. Rev. Lett.}\ }\textbf {\bibinfo {volume} {119}},\ \bibinfo {pages} {250403} (\bibinfo {year} {2017})},\ \Eprint {https://arxiv.org/abs/1704.05234} {arXiv:1704.05234} \BibitemShut {NoStop}%
\bibitem [{\citenamefont {King}\ \emph {et~al.}(2023)\citenamefont {King}, \citenamefont {Heinzl},\ and\ \citenamefont {Blackburn}}]{Pulse}%
  \BibitemOpen
  \bibfield  {author} {\bibinfo {author} {\bibfnamefont {B.}~\bibnamefont {King}}, \bibinfo {author} {\bibfnamefont {T.}~\bibnamefont {Heinzl}},\ and\ \bibinfo {author} {\bibfnamefont {T.~G.}\ \bibnamefont {Blackburn}},\ }\bibfield  {title} {\bibinfo {title} {{Strong field vacuum birefringence in plane wave pulses}},\ }\href {https://doi.org/10.1140/epjc/s10052-023-12074-w} {\bibfield  {journal} {\bibinfo  {journal} {Eur. Phys. J. C}\ }\textbf {\bibinfo {volume} {83}},\ \bibinfo {pages} {901} (\bibinfo {year} {2023})},\ \Eprint {https://arxiv.org/abs/2307.14417} {arXiv:2307.14417} \BibitemShut {NoStop}%
\bibitem [{\citenamefont {Burke}\ \emph {et~al.}(1997)\citenamefont {Burke}, \citenamefont {Field}, \citenamefont {Horton-Smith}, \citenamefont {Spencer}, \citenamefont {Walz}, \citenamefont {Berridge}, \citenamefont {Bugg}, \citenamefont {Shmakov}, \citenamefont {Weidemann}, \citenamefont {Bula}, \citenamefont {McDonald}, \citenamefont {Prebys}, \citenamefont {Bamber}, \citenamefont {Boege}, \citenamefont {Koffas}, \citenamefont {Kotseroglou}, \citenamefont {Melissinos}, \citenamefont {Meyerhofer}, \citenamefont {Reis},\ and\ \citenamefont {Ragg}}]{E144}%
  \BibitemOpen
  \bibfield  {author} {\bibinfo {author} {\bibfnamefont {D.~L.}\ \bibnamefont {Burke}}, \bibinfo {author} {\bibfnamefont {R.~C.}\ \bibnamefont {Field}}, \bibinfo {author} {\bibfnamefont {G.}~\bibnamefont {Horton-Smith}}, \bibinfo {author} {\bibfnamefont {J.~E.}\ \bibnamefont {Spencer}}, \bibinfo {author} {\bibfnamefont {D.}~\bibnamefont {Walz}}, \bibinfo {author} {\bibfnamefont {S.~C.}\ \bibnamefont {Berridge}}, \bibinfo {author} {\bibfnamefont {W.~M.}\ \bibnamefont {Bugg}}, \bibinfo {author} {\bibfnamefont {K.}~\bibnamefont {Shmakov}}, \bibinfo {author} {\bibfnamefont {A.~W.}\ \bibnamefont {Weidemann}}, \bibinfo {author} {\bibfnamefont {C.}~\bibnamefont {Bula}}, \bibinfo {author} {\bibfnamefont {K.~T.}\ \bibnamefont {McDonald}}, \bibinfo {author} {\bibfnamefont {E.~J.}\ \bibnamefont {Prebys}}, \bibinfo {author} {\bibfnamefont {C.}~\bibnamefont {Bamber}}, \bibinfo {author} {\bibfnamefont {S.~J.}\ \bibnamefont {Boege}}, \bibinfo {author} {\bibfnamefont {T.}~\bibnamefont {Koffas}}, \bibinfo {author} {\bibfnamefont {T.}~\bibnamefont {Kotseroglou}}, \bibinfo {author} {\bibfnamefont {A.~C.}\ \bibnamefont {Melissinos}}, \bibinfo {author} {\bibfnamefont {D.~D.}\ \bibnamefont {Meyerhofer}}, \bibinfo {author} {\bibfnamefont {D.~A.}\ \bibnamefont {Reis}},\ and\ \bibinfo {author} {\bibfnamefont {W.}~\bibnamefont {Ragg}},\ }\bibfield  {title} {\bibinfo {title} {{Positron Production in Multiphoton Light-by-Light Scattering}},\ }\href {https://doi.org/10.1103/PhysRevLett.79.1626} {\bibfield  {journal} {\bibinfo  {journal} {Phys. Rev. Lett.}\ }\textbf {\bibinfo {volume} {79}},\ \bibinfo {pages} {1626} (\bibinfo {year} {1997})}\BibitemShut {NoStop}%
\bibitem [{\citenamefont {Seipt}\ and\ \citenamefont {King}(2020)}]{Seipt}%
  \BibitemOpen
  \bibfield  {author} {\bibinfo {author} {\bibfnamefont {D.}~\bibnamefont {Seipt}}\ and\ \bibinfo {author} {\bibfnamefont {B.}~\bibnamefont {King}},\ }\bibfield  {title} {\bibinfo {title} {{Spin- and polarization-dependent locally-constant-field-approximation rates for nonlinear Compton and Breit-Wheeler processes}},\ }\href {https://doi.org/10.1103/PhysRevA.102.052805} {\bibfield  {journal} {\bibinfo  {journal} {Phys. Rev. A}\ }\textbf {\bibinfo {volume} {102}},\ \bibinfo {pages} {052805} (\bibinfo {year} {2020})},\ \Eprint {https://arxiv.org/abs/2007.11837} {arXiv:2007.11837} \BibitemShut {NoStop}%
\bibitem [{\citenamefont {Tang}(2022)}]{Tang}%
  \BibitemOpen
  \bibfield  {author} {\bibinfo {author} {\bibfnamefont {S.}~\bibnamefont {Tang}},\ }\bibfield  {title} {\bibinfo {title} {{Fully polarized nonlinear Breit-Wheeler pair production in pulsed plane waves}},\ }\href {https://doi.org/10.1103/PhysRevD.105.056018} {\bibfield  {journal} {\bibinfo  {journal} {Phys. Rev. D}\ }\textbf {\bibinfo {volume} {105}},\ \bibinfo {pages} {056018} (\bibinfo {year} {2022})},\ \Eprint {https://arxiv.org/abs/2203.05721} {arXiv:2203.05721} \BibitemShut {NoStop}%
\bibitem [{\citenamefont {King}\ and\ \citenamefont {Elkina}(2016)}]{King}%
  \BibitemOpen
  \bibfield  {author} {\bibinfo {author} {\bibfnamefont {B.}~\bibnamefont {King}}\ and\ \bibinfo {author} {\bibfnamefont {N.}~\bibnamefont {Elkina}},\ }\bibfield  {title} {\bibinfo {title} {{Vacuum birefringence in high-energy laser-electron collisions}},\ }\href {https://doi.org/10.1103/PhysRevA.94.062102} {\bibfield  {journal} {\bibinfo  {journal} {Phys. Rev. A}\ }\textbf {\bibinfo {volume} {94}},\ \bibinfo {pages} {062102} (\bibinfo {year} {2016})},\ \Eprint {https://arxiv.org/abs/1603.06946} {arXiv:1603.06946} \BibitemShut {NoStop}%
\bibitem [{\citenamefont {Borysov}\ \emph {et~al.}(2022)\citenamefont {Borysov}, \citenamefont {Heinemann}, \citenamefont {Ilderton}, \citenamefont {King},\ and\ \citenamefont {Potylitsyn}}]{Borysov}%
  \BibitemOpen
  \bibfield  {author} {\bibinfo {author} {\bibfnamefont {O.}~\bibnamefont {Borysov}}, \bibinfo {author} {\bibfnamefont {B.}~\bibnamefont {Heinemann}}, \bibinfo {author} {\bibfnamefont {A.}~\bibnamefont {Ilderton}}, \bibinfo {author} {\bibfnamefont {B.}~\bibnamefont {King}},\ and\ \bibinfo {author} {\bibfnamefont {A.}~\bibnamefont {Potylitsyn}},\ }\bibfield  {title} {\bibinfo {title} {{Using the nonlinear Breit-Wheeler process to test nonlinear vacuum birefringence}},\ }\href {https://doi.org/10.1103/PhysRevD.106.116015} {\bibfield  {journal} {\bibinfo  {journal} {Phys. Rev. D}\ }\textbf {\bibinfo {volume} {106}},\ \bibinfo {pages} {116015} (\bibinfo {year} {2022})},\ \Eprint {https://arxiv.org/abs/2209.12908} {arXiv:2209.12908} \BibitemShut {NoStop}%
\bibitem [{\citenamefont {Lv}\ \emph {et~al.}(2025)\citenamefont {Lv}, \citenamefont {Wan}, \citenamefont {Salamin}, \citenamefont {Zhao}, \citenamefont {Ababekri}, \citenamefont {Xu},\ and\ \citenamefont {Li}}]{Lv}%
  \BibitemOpen
  \bibfield  {author} {\bibinfo {author} {\bibfnamefont {C.}~\bibnamefont {Lv}}, \bibinfo {author} {\bibfnamefont {F.}~\bibnamefont {Wan}}, \bibinfo {author} {\bibfnamefont {Y.~I.}\ \bibnamefont {Salamin}}, \bibinfo {author} {\bibfnamefont {Q.}~\bibnamefont {Zhao}}, \bibinfo {author} {\bibfnamefont {M.}~\bibnamefont {Ababekri}}, \bibinfo {author} {\bibfnamefont {R.}~\bibnamefont {Xu}},\ and\ \bibinfo {author} {\bibfnamefont {J.-X.}\ \bibnamefont {Li}},\ }\bibfield  {title} {\bibinfo {title} {{Generation of High-Brilliance Polarized $\gamma$-Rays Via Vacuum Dichroism-Assisted Vacuum Birefringence}},\ }\href {https://doi.org/10.1002/advs.202417201} {\bibfield  {journal} {\bibinfo  {journal} {Adv. Sci.}\ }\textbf {\bibinfo {volume} {12}},\ \bibinfo {pages} {e17201} (\bibinfo {year} {2025})},\ \Eprint {https://arxiv.org/abs/2401.14075} {arXiv:2401.14075} \BibitemShut {NoStop}%
\bibitem [{\citenamefont {Wu}\ \emph {et~al.}(2025)\citenamefont {Wu}, \citenamefont {Li}, \citenamefont {Chen},\ and\ \citenamefont {Li}}]{Gamma}%
  \BibitemOpen
  \bibfield  {author} {\bibinfo {author} {\bibfnamefont {X.-Z.}\ \bibnamefont {Wu}}, \bibinfo {author} {\bibfnamefont {Y.-F.}\ \bibnamefont {Li}}, \bibinfo {author} {\bibfnamefont {Y.-Y.}\ \bibnamefont {Chen}},\ and\ \bibinfo {author} {\bibfnamefont {Y.-T.}\ \bibnamefont {Li}},\ }\bibfield  {title} {\bibinfo {title} {{Achieving high polarization of photons emitted by unpolarized electrons in ultrastrong laser fields}},\ }\href {https://doi.org/10.1038/s42005-025-02077-2} {\bibfield  {journal} {\bibinfo  {journal} {Commun. Phys.}\ }\textbf {\bibinfo {volume} {8}},\ \bibinfo {pages} {156} (\bibinfo {year} {2025})},\ \Eprint {https://arxiv.org/abs/2404.07038} {arXiv:2404.07038} \BibitemShut {NoStop}%
\bibitem [{\citenamefont {Chen}\ \emph {et~al.}(2025)\citenamefont {Chen}, \citenamefont {Dai}, \citenamefont {Zhuang}, \citenamefont {Jiang}, \citenamefont {Shen},\ and\ \citenamefont {Chen}}]{Lv2}%
  \BibitemOpen
  \bibfield  {author} {\bibinfo {author} {\bibfnamefont {J.-D.}\ \bibnamefont {Chen}}, \bibinfo {author} {\bibfnamefont {Y.-N.}\ \bibnamefont {Dai}}, \bibinfo {author} {\bibfnamefont {K.-H.}\ \bibnamefont {Zhuang}}, \bibinfo {author} {\bibfnamefont {J.-J.}\ \bibnamefont {Jiang}}, \bibinfo {author} {\bibfnamefont {B.}~\bibnamefont {Shen}},\ and\ \bibinfo {author} {\bibfnamefont {Y.-Y.}\ \bibnamefont {Chen}},\ }\bibfield  {title} {\bibinfo {title} {{Angular modulation of nonlinear Breit-Wheeler yield by vacuum dichroism}},\ }\href {https://doi.org/10.1103/PhysRevD.111.036025} {\bibfield  {journal} {\bibinfo  {journal} {Phys. Rev. D}\ }\textbf {\bibinfo {volume} {111}},\ \bibinfo {pages} {036025} (\bibinfo {year} {2025})},\ \Eprint {https://arxiv.org/abs/2412.00745} {arXiv:2412.00745} \BibitemShut {NoStop}%
\bibitem [{\citenamefont {Wang}\ \emph {et~al.}(2026)\citenamefont {Wang}, \citenamefont {Wu}, \citenamefont {Qin}, \citenamefont {Han}, \citenamefont {Xie}, \citenamefont {Li}, \citenamefont {Song},\ and\ \citenamefont {Li}}]{Wang}%
  \BibitemOpen
  \bibfield  {author} {\bibinfo {author} {\bibfnamefont {D.-L.}\ \bibnamefont {Wang}}, \bibinfo {author} {\bibfnamefont {X.-Z.}\ \bibnamefont {Wu}}, \bibinfo {author} {\bibfnamefont {R.-Q.}\ \bibnamefont {Qin}}, \bibinfo {author} {\bibfnamefont {J.-T.}\ \bibnamefont {Han}}, \bibinfo {author} {\bibfnamefont {P.-P.}\ \bibnamefont {Xie}}, \bibinfo {author} {\bibfnamefont {B.-J.}\ \bibnamefont {Li}}, \bibinfo {author} {\bibfnamefont {H.-H.}\ \bibnamefont {Song}},\ and\ \bibinfo {author} {\bibfnamefont {Y.-F.}\ \bibnamefont {Li}},\ }\bibfield  {title} {\bibinfo {title} {{Probing vacuum birefringence in an ultrastrong laser field via high-energy gamma-ray polarimetry}},\ }\href {https://doi.org/10.1016/j.physletb.2026.140517} {\bibfield  {journal} {\bibinfo  {journal} {Phys. Lett. B}\ }\textbf {\bibinfo {volume} {878}},\ \bibinfo {pages} {140517} (\bibinfo {year} {2026})},\ \Eprint {https://arxiv.org/abs/2603.05282} {arXiv:2603.05282} \BibitemShut {NoStop}%
\bibitem [{\citenamefont {Karbstein}\ \emph {et~al.}(2021)\citenamefont {Karbstein}, \citenamefont {Sundqvist}, \citenamefont {Schulze}, \citenamefont {Uschmann}, \citenamefont {Gies},\ and\ \citenamefont {Paulus}}]{Xray}%
  \BibitemOpen
  \bibfield  {author} {\bibinfo {author} {\bibfnamefont {F.}~\bibnamefont {Karbstein}}, \bibinfo {author} {\bibfnamefont {C.}~\bibnamefont {Sundqvist}}, \bibinfo {author} {\bibfnamefont {K.~S.}\ \bibnamefont {Schulze}}, \bibinfo {author} {\bibfnamefont {I.}~\bibnamefont {Uschmann}}, \bibinfo {author} {\bibfnamefont {H.}~\bibnamefont {Gies}},\ and\ \bibinfo {author} {\bibfnamefont {G.~G.}\ \bibnamefont {Paulus}},\ }\bibfield  {title} {\bibinfo {title} {{Vacuum birefringence at x-ray free-electron lasers}},\ }\href {https://doi.org/10.1088/1367-2630/ac1df4} {\bibfield  {journal} {\bibinfo  {journal} {New J. Phys.}\ }\textbf {\bibinfo {volume} {23}},\ \bibinfo {pages} {095001} (\bibinfo {year} {2021})},\ \Eprint {https://arxiv.org/abs/2105.13869} {arXiv:2105.13869} \BibitemShut {NoStop}%
\bibitem [{\citenamefont {Karbstein}\ and\ \citenamefont {Oude~Weernink}(2021)}]{Offset}%
  \BibitemOpen
  \bibfield  {author} {\bibinfo {author} {\bibfnamefont {F.}~\bibnamefont {Karbstein}}\ and\ \bibinfo {author} {\bibfnamefont {R.~R. Q. P.~T.}\ \bibnamefont {Oude~Weernink}},\ }\bibfield  {title} {\bibinfo {title} {{X-ray vacuum diffraction at finite spatiotemporal offset}},\ }\href {https://doi.org/10.1103/PhysRevD.104.076015} {\bibfield  {journal} {\bibinfo  {journal} {Phys. Rev. D}\ }\textbf {\bibinfo {volume} {104}},\ \bibinfo {pages} {076015} (\bibinfo {year} {2021})},\ \Eprint {https://arxiv.org/abs/2107.09632} {arXiv:2107.09632} \BibitemShut {NoStop}%
\bibitem [{\citenamefont {Karbstein}\ and\ \citenamefont {Sch{\"u}tze}(2025)}]{Parax}%
  \BibitemOpen
  \bibfield  {author} {\bibinfo {author} {\bibfnamefont {F.}~\bibnamefont {Karbstein}}\ and\ \bibinfo {author} {\bibfnamefont {F.}~\bibnamefont {Sch{\"u}tze}},\ }\bibfield  {title} {\bibinfo {title} {{Limitations of the paraxial beam model in the study of quantum vacuum signals}},\ }\href {https://doi.org/10.1103/bmxl-776l} {\bibfield  {journal} {\bibinfo  {journal} {Phys. Rev. D}\ }\textbf {\bibinfo {volume} {111}},\ \bibinfo {pages} {096026} (\bibinfo {year} {2025})},\ \Eprint {https://arxiv.org/abs/2503.04368} {arXiv:2503.04368} \BibitemShut {NoStop}%
\bibitem [{\citenamefont {Matheron}\ \emph {et~al.}(2026)\citenamefont {Matheron}, \citenamefont {{\v S}m{\'i}d}, \citenamefont {Zepf},\ and\ \citenamefont {Karbstein}}]{Math}%
  \BibitemOpen
  \bibfield  {author} {\bibinfo {author} {\bibfnamefont {A.}~\bibnamefont {Matheron}}, \bibinfo {author} {\bibfnamefont {M.}~\bibnamefont {{\v S}m{\'i}d}}, \bibinfo {author} {\bibfnamefont {M.}~\bibnamefont {Zepf}},\ and\ \bibinfo {author} {\bibfnamefont {F.}~\bibnamefont {Karbstein}},\ }\bibfield  {title} {\bibinfo {title} {{Simulating vacuum birefringence with a diffractive beam propagation code}},\ }\href {https://doi.org/10.1103/qqcw-461k} {\bibfield  {journal} {\bibinfo  {journal} {Phys. Rev. D}\ }\textbf {\bibinfo {volume} {113}},\ \bibinfo {pages} {033005} (\bibinfo {year} {2026})},\ \Eprint {https://arxiv.org/abs/2512.17641} {arXiv:2512.17641} \BibitemShut {NoStop}%
\bibitem [{\citenamefont {Karbstein}\ and\ \citenamefont {Mosman}(2017)}]{Mosman}%
  \BibitemOpen
  \bibfield  {author} {\bibinfo {author} {\bibfnamefont {F.}~\bibnamefont {Karbstein}}\ and\ \bibinfo {author} {\bibfnamefont {E.~A.}\ \bibnamefont {Mosman}},\ }\bibfield  {title} {\bibinfo {title} {{Photon polarization tensor in pulsed Hermite- and Laguerre-Gaussian beams}},\ }\href {https://doi.org/10.1103/PhysRevD.96.116004} {\bibfield  {journal} {\bibinfo  {journal} {Phys. Rev. D}\ }\textbf {\bibinfo {volume} {96}},\ \bibinfo {pages} {116004} (\bibinfo {year} {2017})},\ \Eprint {https://arxiv.org/abs/1711.06151} {arXiv:1711.06151} \BibitemShut {NoStop}%
\bibitem [{\citenamefont {Kazinski}\ and\ \citenamefont {Sokolov}(2026)}]{Kaz}%
  \BibitemOpen
  \bibfield  {author} {\bibinfo {author} {\bibfnamefont {P.~O.}\ \bibnamefont {Kazinski}}\ and\ \bibinfo {author} {\bibfnamefont {A.~A.}\ \bibnamefont {Sokolov}},\ }\bibfield  {title} {\bibinfo {title} {{High-energy photon hologram of a photon gas}},\ }\href {https://doi.org/10.1103/hr3m-qrq2} {\bibfield  {journal} {\bibinfo  {journal} {Phys. Rev. D}\ }\textbf {\bibinfo {volume} {114}},\ \bibinfo {pages} {016032} (\bibinfo {year} {2026})},\ \Eprint {https://arxiv.org/abs/2604.21835} {arXiv:2604.21835} \BibitemShut {NoStop}%
\bibitem [{\citenamefont {Allen}\ \emph {et~al.}(1992)\citenamefont {Allen}, \citenamefont {Beijersbergen}, \citenamefont {Spreeuw},\ and\ \citenamefont {Woerdman}}]{Allen}%
  \BibitemOpen
  \bibfield  {author} {\bibinfo {author} {\bibfnamefont {L.}~\bibnamefont {Allen}}, \bibinfo {author} {\bibfnamefont {M.~W.}\ \bibnamefont {Beijersbergen}}, \bibinfo {author} {\bibfnamefont {R.~J.~C.}\ \bibnamefont {Spreeuw}},\ and\ \bibinfo {author} {\bibfnamefont {J.~P.}\ \bibnamefont {Woerdman}},\ }\bibfield  {title} {\bibinfo {title} {{Orbital angular momentum of light and the transformation of Laguerre-Gaussian laser modes}},\ }\href {https://doi.org/10.1103/PhysRevA.45.8185} {\bibfield  {journal} {\bibinfo  {journal} {Phys. Rev. A}\ }\textbf {\bibinfo {volume} {45}},\ \bibinfo {pages} {8185} (\bibinfo {year} {1992})}\BibitemShut {NoStop}%
\bibitem [{\citenamefont {Bliokh}\ \emph {et~al.}(2010)\citenamefont {Bliokh}, \citenamefont {Alonso}, \citenamefont {Ostrovskaya},\ and\ \citenamefont {Aiello}}]{Bliokh}%
  \BibitemOpen
  \bibfield  {author} {\bibinfo {author} {\bibfnamefont {K.~Y.}\ \bibnamefont {Bliokh}}, \bibinfo {author} {\bibfnamefont {M.~A.}\ \bibnamefont {Alonso}}, \bibinfo {author} {\bibfnamefont {E.~A.}\ \bibnamefont {Ostrovskaya}},\ and\ \bibinfo {author} {\bibfnamefont {A.}~\bibnamefont {Aiello}},\ }\bibfield  {title} {\bibinfo {title} {{Angular momenta and spin-orbit interaction of nonparaxial light in free space}},\ }\href {https://doi.org/10.1103/PhysRevA.82.063825} {\bibfield  {journal} {\bibinfo  {journal} {Phys. Rev. A}\ }\textbf {\bibinfo {volume} {82}},\ \bibinfo {pages} {063825} (\bibinfo {year} {2010})},\ \Eprint {https://arxiv.org/abs/1006.3876} {arXiv:1006.3876} \BibitemShut {NoStop}%
\bibitem [{\citenamefont {Ivanov}(2022)}]{Ivanov}%
  \BibitemOpen
  \bibfield  {author} {\bibinfo {author} {\bibfnamefont {I.~P.}\ \bibnamefont {Ivanov}},\ }\bibfield  {title} {\bibinfo {title} {{Promises and challenges of high-energy vortex states collisions}},\ }\href {https://doi.org/10.1016/j.ppnp.2022.103987} {\bibfield  {journal} {\bibinfo  {journal} {Prog. Part. Nucl. Phys.}\ }\textbf {\bibinfo {volume} {127}},\ \bibinfo {pages} {103987} (\bibinfo {year} {2022})},\ \Eprint {https://arxiv.org/abs/2205.00412} {arXiv:2205.00412} \BibitemShut {NoStop}%
\bibitem [{\citenamefont {Guo}\ \emph {et~al.}(2024)\citenamefont {Guo}, \citenamefont {Ababekri}, \citenamefont {Lu}, \citenamefont {Xu},\ and\ \citenamefont {Li}}]{GuoReview}%
  \BibitemOpen
  \bibfield  {author} {\bibinfo {author} {\bibfnamefont {R.}~\bibnamefont {Guo}}, \bibinfo {author} {\bibfnamefont {M.}~\bibnamefont {Ababekri}}, \bibinfo {author} {\bibfnamefont {Z.}~\bibnamefont {Lu}}, \bibinfo {author} {\bibfnamefont {Z.}~\bibnamefont {Xu}},\ and\ \bibinfo {author} {\bibfnamefont {J.}~\bibnamefont {Li}},\ }\bibfield  {title} {\bibinfo {title} {{Generation and Collision of High-energy Vortex Particles: Advances, Prospects and Challenges}},\ }\href {https://doi.org/10.7538/yzk.2024.youxian.0425} {\bibfield  {journal} {\bibinfo  {journal} {At. Energy Sci. Technol.}\ }\textbf {\bibinfo {volume} {58}},\ \bibinfo {pages} {1169} (\bibinfo {year} {2024})},\ \bibinfo {note} {in Chinese}\BibitemShut {NoStop}%
\bibitem [{\citenamefont {Ivanov}(2026)}]{Ivanov26}%
  \BibitemOpen
  \bibfield  {author} {\bibinfo {author} {\bibfnamefont {I.~P.}\ \bibnamefont {Ivanov}},\ }\bibfield  {title} {\bibinfo {title} {{Vortex States as a Novel Tool for Nuclear and Particle Physics}},\ }\href {https://doi.org/10.15407/ujpe71.2.100} {\bibfield  {journal} {\bibinfo  {journal} {Ukr. J. Phys.}\ }\textbf {\bibinfo {volume} {71}},\ \bibinfo {pages} {100} (\bibinfo {year} {2026})}\BibitemShut {NoStop}%
\bibitem [{\citenamefont {Jentschura}\ and\ \citenamefont {Serbo}(2011)}]{Serbo}%
  \BibitemOpen
  \bibfield  {author} {\bibinfo {author} {\bibfnamefont {U.~D.}\ \bibnamefont {Jentschura}}\ and\ \bibinfo {author} {\bibfnamefont {V.~G.}\ \bibnamefont {Serbo}},\ }\bibfield  {title} {\bibinfo {title} {{Generation of High-Energy Photons with Large Orbital Angular Momentum by Compton Backscattering}},\ }\href {https://doi.org/10.1103/PhysRevLett.106.013001} {\bibfield  {journal} {\bibinfo  {journal} {Phys. Rev. Lett.}\ }\textbf {\bibinfo {volume} {106}},\ \bibinfo {pages} {013001} (\bibinfo {year} {2011})},\ \Eprint {https://arxiv.org/abs/1008.4788} {arXiv:1008.4788} \BibitemShut {NoStop}%
\bibitem [{\citenamefont {Liao}\ \emph {et~al.}(2026{\natexlab{a}})\citenamefont {Liao}, \citenamefont {Teng},\ and\ \citenamefont {Wang}}]{LiaoTrade}%
  \BibitemOpen
  \bibfield  {author} {\bibinfo {author} {\bibfnamefont {Y.}~\bibnamefont {Liao}}, \bibinfo {author} {\bibfnamefont {Z.}~\bibnamefont {Teng}},\ and\ \bibinfo {author} {\bibfnamefont {H.-L.}\ \bibnamefont {Wang}},\ }\href@noop {} {\bibinfo {title} {{Backward Compton scattering with three vortex particles}}} (\bibinfo {year} {2026}{\natexlab{a}}),\ \Eprint {https://arxiv.org/abs/2609.08758} {arXiv:2609.08758} \BibitemShut {NoStop}%
\bibitem [{\citenamefont {Ababekri}\ \emph {et~al.}(2024{\natexlab{a}})\citenamefont {Ababekri}, \citenamefont {Wang}, \citenamefont {Guo}, \citenamefont {Li},\ and\ \citenamefont {Li}}]{LaserElectron}%
  \BibitemOpen
  \bibfield  {author} {\bibinfo {author} {\bibfnamefont {M.}~\bibnamefont {Ababekri}}, \bibinfo {author} {\bibfnamefont {Y.}~\bibnamefont {Wang}}, \bibinfo {author} {\bibfnamefont {R.-T.}\ \bibnamefont {Guo}}, \bibinfo {author} {\bibfnamefont {Z.-P.}\ \bibnamefont {Li}},\ and\ \bibinfo {author} {\bibfnamefont {J.-X.}\ \bibnamefont {Li}},\ }\bibfield  {title} {\bibinfo {title} {{Dynamics of relativistic vortex electrons in external laser fields}},\ }\href {https://doi.org/10.1103/PhysRevA.110.052207} {\bibfield  {journal} {\bibinfo  {journal} {Phys. Rev. A}\ }\textbf {\bibinfo {volume} {110}},\ \bibinfo {pages} {052207} (\bibinfo {year} {2024}{\natexlab{a}})},\ \Eprint {https://arxiv.org/abs/2408.02390} {arXiv:2408.02390} \BibitemShut {NoStop}%
\bibitem [{\citenamefont {Ababekri}\ \emph {et~al.}(2024{\natexlab{b}})\citenamefont {Ababekri}, \citenamefont {Guo}, \citenamefont {Wan}, \citenamefont {Qiao}, \citenamefont {Li}, \citenamefont {Lv}, \citenamefont {Zhang}, \citenamefont {Zhou}, \citenamefont {Gu},\ and\ \citenamefont {Li}}]{AbSpin}%
  \BibitemOpen
  \bibfield  {author} {\bibinfo {author} {\bibfnamefont {M.}~\bibnamefont {Ababekri}}, \bibinfo {author} {\bibfnamefont {R.-T.}\ \bibnamefont {Guo}}, \bibinfo {author} {\bibfnamefont {F.}~\bibnamefont {Wan}}, \bibinfo {author} {\bibfnamefont {B.}~\bibnamefont {Qiao}}, \bibinfo {author} {\bibfnamefont {Z.}~\bibnamefont {Li}}, \bibinfo {author} {\bibfnamefont {C.}~\bibnamefont {Lv}}, \bibinfo {author} {\bibfnamefont {B.}~\bibnamefont {Zhang}}, \bibinfo {author} {\bibfnamefont {W.}~\bibnamefont {Zhou}}, \bibinfo {author} {\bibfnamefont {Y.}~\bibnamefont {Gu}},\ and\ \bibinfo {author} {\bibfnamefont {J.-X.}\ \bibnamefont {Li}},\ }\bibfield  {title} {\bibinfo {title} {{Vortex $\gamma$ photon generation via spin-to-orbital angular momentum transfer in nonlinear Compton scattering}},\ }\href {https://doi.org/10.1103/PhysRevD.109.016005} {\bibfield  {journal} {\bibinfo  {journal} {Phys. Rev. D}\ }\textbf {\bibinfo {volume} {109}},\ \bibinfo {pages} {016005} (\bibinfo {year} {2024}{\natexlab{b}})},\ \Eprint {https://arxiv.org/abs/2211.05467} {arXiv:2211.05467} \BibitemShut {NoStop}%
\bibitem [{\citenamefont {Jiang}\ \emph {et~al.}(2025)\citenamefont {Jiang}, \citenamefont {Zhuang}, \citenamefont {Chen}, \citenamefont {Li},\ and\ \citenamefont {Chen}}]{Jiang}%
  \BibitemOpen
  \bibfield  {author} {\bibinfo {author} {\bibfnamefont {J.-J.}\ \bibnamefont {Jiang}}, \bibinfo {author} {\bibfnamefont {K.-H.}\ \bibnamefont {Zhuang}}, \bibinfo {author} {\bibfnamefont {J.-D.}\ \bibnamefont {Chen}}, \bibinfo {author} {\bibfnamefont {J.-X.}\ \bibnamefont {Li}},\ and\ \bibinfo {author} {\bibfnamefont {Y.-Y.}\ \bibnamefont {Chen}},\ }\bibfield  {title} {\bibinfo {title} {{Controlling the Polarization and Vortex Charge of $\gamma$ Photons via Nonlinear Compton Scattering}},\ }\href {https://doi.org/10.1103/PhysRevLett.134.153802} {\bibfield  {journal} {\bibinfo  {journal} {Phys. Rev. Lett.}\ }\textbf {\bibinfo {volume} {134}},\ \bibinfo {pages} {153802} (\bibinfo {year} {2025})}\BibitemShut {NoStop}%
\bibitem [{\citenamefont {Liao}\ \emph {et~al.}(2025)\citenamefont {Liao}, \citenamefont {Wang},\ and\ \citenamefont {Wu}}]{Liao}%
  \BibitemOpen
  \bibfield  {author} {\bibinfo {author} {\bibfnamefont {Y.}~\bibnamefont {Liao}}, \bibinfo {author} {\bibfnamefont {Q.-Y.}\ \bibnamefont {Wang}},\ and\ \bibinfo {author} {\bibfnamefont {Y.}~\bibnamefont {Wu}},\ }\bibfield  {title} {\bibinfo {title} {{All-vortex nonlinear Compton scattering in a polarized laser field}},\ }\href {https://doi.org/10.1103/gxs8-vgbj} {\bibfield  {journal} {\bibinfo  {journal} {Phys. Rev. D}\ }\textbf {\bibinfo {volume} {112}},\ \bibinfo {pages} {033004} (\bibinfo {year} {2025})},\ \Eprint {https://arxiv.org/abs/2504.04425} {arXiv:2504.04425} \BibitemShut {NoStop}%
\bibitem [{\citenamefont {Ababekri}\ \emph {et~al.}(2024{\natexlab{c}})\citenamefont {Ababekri}, \citenamefont {Zhou}, \citenamefont {Guo}, \citenamefont {Ren}, \citenamefont {Kou}, \citenamefont {Zhao}, \citenamefont {Li},\ and\ \citenamefont {Li}}]{AbPair}%
  \BibitemOpen
  \bibfield  {author} {\bibinfo {author} {\bibfnamefont {M.}~\bibnamefont {Ababekri}}, \bibinfo {author} {\bibfnamefont {J.-L.}\ \bibnamefont {Zhou}}, \bibinfo {author} {\bibfnamefont {R.-T.}\ \bibnamefont {Guo}}, \bibinfo {author} {\bibfnamefont {Y.-Z.}\ \bibnamefont {Ren}}, \bibinfo {author} {\bibfnamefont {Y.-H.}\ \bibnamefont {Kou}}, \bibinfo {author} {\bibfnamefont {Q.}~\bibnamefont {Zhao}}, \bibinfo {author} {\bibfnamefont {Z.-P.}\ \bibnamefont {Li}},\ and\ \bibinfo {author} {\bibfnamefont {J.-X.}\ \bibnamefont {Li}},\ }\bibfield  {title} {\bibinfo {title} {{Generation of ultrarelativistic vortex leptons with large orbital angular momenta}},\ }\href {https://doi.org/10.1103/PhysRevD.110.076024} {\bibfield  {journal} {\bibinfo  {journal} {Phys. Rev. D}\ }\textbf {\bibinfo {volume} {110}},\ \bibinfo {pages} {076024} (\bibinfo {year} {2024}{\natexlab{c}})},\ \Eprint {https://arxiv.org/abs/2404.11952} {arXiv:2404.11952} \BibitemShut {NoStop}%
\bibitem [{\citenamefont {Zuo}\ \emph {et~al.}(2026)\citenamefont {Zuo}, \citenamefont {Xie}, \citenamefont {Shi},\ and\ \citenamefont {Li}}]{Zuo}%
  \BibitemOpen
  \bibfield  {author} {\bibinfo {author} {\bibfnamefont {Z.-Y.}\ \bibnamefont {Zuo}}, \bibinfo {author} {\bibfnamefont {P.-P.}\ \bibnamefont {Xie}}, \bibinfo {author} {\bibfnamefont {X.-N.}\ \bibnamefont {Shi}},\ and\ \bibinfo {author} {\bibfnamefont {Y.-F.}\ \bibnamefont {Li}},\ }\href@noop {} {\bibinfo {title} {{Photon Orbital Angular Momentum Control by Electron Wavepackets in Nonlinear Compton Scattering}}} (\bibinfo {year} {2026}),\ \Eprint {https://arxiv.org/abs/2608.01323} {arXiv:2608.01323} \BibitemShut {NoStop}%
\bibitem [{\citenamefont {Zhou}\ \emph {et~al.}(2026)\citenamefont {Zhou}, \citenamefont {Ababekri}, \citenamefont {Ren}, \citenamefont {Wang}, \citenamefont {Guo}, \citenamefont {Chen}, \citenamefont {Kou}, \citenamefont {Li},\ and\ \citenamefont {Li}}]{Zhou}%
  \BibitemOpen
  \bibfield  {author} {\bibinfo {author} {\bibfnamefont {J.-L.}\ \bibnamefont {Zhou}}, \bibinfo {author} {\bibfnamefont {M.}~\bibnamefont {Ababekri}}, \bibinfo {author} {\bibfnamefont {Y.-Z.}\ \bibnamefont {Ren}}, \bibinfo {author} {\bibfnamefont {Y.}~\bibnamefont {Wang}}, \bibinfo {author} {\bibfnamefont {R.-T.}\ \bibnamefont {Guo}}, \bibinfo {author} {\bibfnamefont {Z.-H.}\ \bibnamefont {Chen}}, \bibinfo {author} {\bibfnamefont {Y.-H.}\ \bibnamefont {Kou}}, \bibinfo {author} {\bibfnamefont {Z.-P.}\ \bibnamefont {Li}},\ and\ \bibinfo {author} {\bibfnamefont {J.-X.}\ \bibnamefont {Li}},\ }\href@noop {} {\bibinfo {title} {{Manipulation of Superposed Vortex States of $\gamma$ Photon via Nonlinear Compton Scattering}}} (\bibinfo {year} {2026}),\ \Eprint {https://arxiv.org/abs/2604.13724} {arXiv:2604.13724} \BibitemShut {NoStop}%
\bibitem [{\citenamefont {Ren}\ \emph {et~al.}(2026)\citenamefont {Ren}, \citenamefont {Ababekri}, \citenamefont {Zhou}, \citenamefont {Wan}, \citenamefont {Zhao}, \citenamefont {Li}, \citenamefont {Xue}, \citenamefont {Huang}, \citenamefont {Chen}, \citenamefont {Xu},\ and\ \citenamefont {Li}}]{Ren}%
  \BibitemOpen
  \bibfield  {author} {\bibinfo {author} {\bibfnamefont {Y.-Z.}\ \bibnamefont {Ren}}, \bibinfo {author} {\bibfnamefont {M.}~\bibnamefont {Ababekri}}, \bibinfo {author} {\bibfnamefont {J.-L.}\ \bibnamefont {Zhou}}, \bibinfo {author} {\bibfnamefont {F.}~\bibnamefont {Wan}}, \bibinfo {author} {\bibfnamefont {Q.}~\bibnamefont {Zhao}}, \bibinfo {author} {\bibfnamefont {Z.-P.}\ \bibnamefont {Li}}, \bibinfo {author} {\bibfnamefont {K.}~\bibnamefont {Xue}}, \bibinfo {author} {\bibfnamefont {Y.-Q.}\ \bibnamefont {Huang}}, \bibinfo {author} {\bibfnamefont {Z.-H.}\ \bibnamefont {Chen}}, \bibinfo {author} {\bibfnamefont {Z.-F.}\ \bibnamefont {Xu}},\ and\ \bibinfo {author} {\bibfnamefont {J.-X.}\ \bibnamefont {Li}},\ }\href@noop {} {\bibinfo {title} {{Generating Vector-Vortex $\gamma$ Photons by Nonlinear Compton Scattering}}} (\bibinfo {year} {2026}),\ \Eprint {https://arxiv.org/abs/2609.35208} {arXiv:2609.35208} \BibitemShut {NoStop}%
\bibitem [{\citenamefont {Aboushelbaya}\ \emph {et~al.}(2019)\citenamefont {Aboushelbaya}, \citenamefont {Glize}, \citenamefont {Savin}, \citenamefont {Mayr}, \citenamefont {Spiers}, \citenamefont {Wang}, \citenamefont {Collier}, \citenamefont {Marklund}, \citenamefont {Trines}, \citenamefont {Bingham},\ and\ \citenamefont {Norreys}}]{Abou}%
  \BibitemOpen
  \bibfield  {author} {\bibinfo {author} {\bibfnamefont {R.}~\bibnamefont {Aboushelbaya}}, \bibinfo {author} {\bibfnamefont {K.}~\bibnamefont {Glize}}, \bibinfo {author} {\bibfnamefont {A.~F.}\ \bibnamefont {Savin}}, \bibinfo {author} {\bibfnamefont {M.}~\bibnamefont {Mayr}}, \bibinfo {author} {\bibfnamefont {B.}~\bibnamefont {Spiers}}, \bibinfo {author} {\bibfnamefont {R.}~\bibnamefont {Wang}}, \bibinfo {author} {\bibfnamefont {J.}~\bibnamefont {Collier}}, \bibinfo {author} {\bibfnamefont {M.}~\bibnamefont {Marklund}}, \bibinfo {author} {\bibfnamefont {R.~M. G.~M.}\ \bibnamefont {Trines}}, \bibinfo {author} {\bibfnamefont {R.}~\bibnamefont {Bingham}},\ and\ \bibinfo {author} {\bibfnamefont {P.~A.}\ \bibnamefont {Norreys}},\ }\bibfield  {title} {\bibinfo {title} {{Orbital Angular Momentum Coupling in Elastic Photon-Photon Scattering}},\ }\href {https://doi.org/10.1103/PhysRevLett.123.113604} {\bibfield  {journal} {\bibinfo  {journal} {Phys. Rev. Lett.}\ }\textbf {\bibinfo {volume} {123}},\ \bibinfo {pages} {113604} (\bibinfo {year} {2019})},\ \Eprint {https://arxiv.org/abs/1902.05928} {arXiv:1902.05928} \BibitemShut {NoStop}%
\bibitem [{\citenamefont {Dumlu}\ \emph {et~al.}(2022)\citenamefont {Dumlu}, \citenamefont {Nakamiya},\ and\ \citenamefont {Tanaka}}]{Dumlu}%
  \BibitemOpen
  \bibfield  {author} {\bibinfo {author} {\bibfnamefont {C.~K.}\ \bibnamefont {Dumlu}}, \bibinfo {author} {\bibfnamefont {Y.}~\bibnamefont {Nakamiya}},\ and\ \bibinfo {author} {\bibfnamefont {K.~A.}\ \bibnamefont {Tanaka}},\ }\bibfield  {title} {\bibinfo {title} {{QED vacuum nonlinearity in Laguerre-Gauss beams}},\ }\href {https://doi.org/10.1103/PhysRevD.106.116001} {\bibfield  {journal} {\bibinfo  {journal} {Phys. Rev. D}\ }\textbf {\bibinfo {volume} {106}},\ \bibinfo {pages} {116001} (\bibinfo {year} {2022})},\ \Eprint {https://arxiv.org/abs/2208.04736} {arXiv:2208.04736} \BibitemShut {NoStop}%
\bibitem [{\citenamefont {Bu}\ \emph {et~al.}(2026)\citenamefont {Bu}, \citenamefont {Zhang}, \citenamefont {Liu}, \citenamefont {Shen}, \citenamefont {Li}, \citenamefont {Ivanov},\ and\ \citenamefont {Ji}}]{Bu}%
  \BibitemOpen
  \bibfield  {author} {\bibinfo {author} {\bibfnamefont {Z.}~\bibnamefont {Bu}}, \bibinfo {author} {\bibfnamefont {L.}~\bibnamefont {Zhang}}, \bibinfo {author} {\bibfnamefont {S.}~\bibnamefont {Liu}}, \bibinfo {author} {\bibfnamefont {B.}~\bibnamefont {Shen}}, \bibinfo {author} {\bibfnamefont {R.}~\bibnamefont {Li}}, \bibinfo {author} {\bibfnamefont {I.~P.}\ \bibnamefont {Ivanov}},\ and\ \bibinfo {author} {\bibfnamefont {L.}~\bibnamefont {Ji}},\ }\bibfield  {title} {\bibinfo {title} {{Super light-by-light scattering in vacuum induced by intense vortex lasers}},\ }\href {https://doi.org/10.1038/s42005-026-02556-0} {\bibfield  {journal} {\bibinfo  {journal} {Commun. Phys.}\ }\textbf {\bibinfo {volume} {9}},\ \bibinfo {pages} {144} (\bibinfo {year} {2026})},\ \Eprint {https://arxiv.org/abs/2502.14286} {arXiv:2502.14286} \BibitemShut {NoStop}%
\bibitem [{\citenamefont {Marrucci}\ \emph {et~al.}(2006)\citenamefont {Marrucci}, \citenamefont {Manzo},\ and\ \citenamefont {Paparo}}]{Marrucci}%
  \BibitemOpen
  \bibfield  {author} {\bibinfo {author} {\bibfnamefont {L.}~\bibnamefont {Marrucci}}, \bibinfo {author} {\bibfnamefont {C.}~\bibnamefont {Manzo}},\ and\ \bibinfo {author} {\bibfnamefont {D.}~\bibnamefont {Paparo}},\ }\bibfield  {title} {\bibinfo {title} {{Optical Spin-to-Orbital Angular Momentum Conversion in Inhomogeneous Anisotropic Media}},\ }\href {https://doi.org/10.1103/PhysRevLett.96.163905} {\bibfield  {journal} {\bibinfo  {journal} {Phys. Rev. Lett.}\ }\textbf {\bibinfo {volume} {96}},\ \bibinfo {pages} {163905} (\bibinfo {year} {2006})},\ \Eprint {https://arxiv.org/abs/0712.0099} {arXiv:0712.0099} \BibitemShut {NoStop}%
\bibitem [{\citenamefont {Brasselet}(2013)}]{Brasselet}%
  \BibitemOpen
  \bibfield  {author} {\bibinfo {author} {\bibfnamefont {E.}~\bibnamefont {Brasselet}},\ }\bibfield  {title} {\bibinfo {title} {{Optical angular momentum conversion in a nanoslit: comment}},\ }\href {https://doi.org/10.1364/OL.38.003890} {\bibfield  {journal} {\bibinfo  {journal} {Opt. Lett.}\ }\textbf {\bibinfo {volume} {38}},\ \bibinfo {pages} {3890} (\bibinfo {year} {2013})}\BibitemShut {NoStop}%
\bibitem [{\citenamefont {Savarese}\ \emph {et~al.}(2025)\citenamefont {Savarese}, \citenamefont {Bansal}, \citenamefont {Ammendola}, \citenamefont {Barboza}, \citenamefont {Salvatore}, \citenamefont {Oscurato}, \citenamefont {Piccirillo}, \citenamefont {Di~Colandrea}, \citenamefont {Marrucci},\ and\ \citenamefont {Cardano}}]{Savarese}%
  \BibitemOpen
  \bibfield  {author} {\bibinfo {author} {\bibfnamefont {P.}~\bibnamefont {Savarese}}, \bibinfo {author} {\bibfnamefont {S.}~\bibnamefont {Bansal}}, \bibinfo {author} {\bibfnamefont {M.~G.}\ \bibnamefont {Ammendola}}, \bibinfo {author} {\bibfnamefont {R.}~\bibnamefont {Barboza}}, \bibinfo {author} {\bibfnamefont {M.}~\bibnamefont {Salvatore}}, \bibinfo {author} {\bibfnamefont {S.~L.}\ \bibnamefont {Oscurato}}, \bibinfo {author} {\bibfnamefont {B.}~\bibnamefont {Piccirillo}}, \bibinfo {author} {\bibfnamefont {F.}~\bibnamefont {Di~Colandrea}}, \bibinfo {author} {\bibfnamefont {L.}~\bibnamefont {Marrucci}},\ and\ \bibinfo {author} {\bibfnamefont {F.}~\bibnamefont {Cardano}},\ }\bibfield  {title} {\bibinfo {title} {{Electrically tunable liquid-crystal metasurfaces with patterned birefringence and dichroism}},\ }\href {https://doi.org/10.1063/5.0261491} {\bibfield  {journal} {\bibinfo  {journal} {APL Photonics}\ }\textbf {\bibinfo {volume} {10}},\ \bibinfo {pages} {050802} (\bibinfo {year} {2025})},\ \Eprint {https://arxiv.org/abs/2501.17680} {arXiv:2501.17680} \BibitemShut {NoStop}%
\bibitem [{\citenamefont {Furry}(1951)}]{Furry}%
  \BibitemOpen
  \bibfield  {author} {\bibinfo {author} {\bibfnamefont {W.~H.}\ \bibnamefont {Furry}},\ }\bibfield  {title} {\bibinfo {title} {{On Bound States and Scattering in Positron Theory}},\ }\href {https://doi.org/10.1103/PhysRev.81.115} {\bibfield  {journal} {\bibinfo  {journal} {Phys. Rev.}\ }\textbf {\bibinfo {volume} {81}},\ \bibinfo {pages} {115} (\bibinfo {year} {1951})}\BibitemShut {NoStop}%
\bibitem [{\citenamefont {Heisenberg}\ and\ \citenamefont {Euler}(1936)}]{EH}%
  \BibitemOpen
  \bibfield  {author} {\bibinfo {author} {\bibfnamefont {W.}~\bibnamefont {Heisenberg}}\ and\ \bibinfo {author} {\bibfnamefont {H.}~\bibnamefont {Euler}},\ }\bibfield  {title} {\bibinfo {title} {{Folgerungen aus der Diracschen Theorie des Positrons}},\ }\href {https://doi.org/10.1007/BF01343663} {\bibfield  {journal} {\bibinfo  {journal} {Z. Phys.}\ }\textbf {\bibinfo {volume} {98}},\ \bibinfo {pages} {714} (\bibinfo {year} {1936})}\BibitemShut {NoStop}%
\bibitem [{\citenamefont {Podszus}\ and\ \citenamefont {Di~Piazza}(2019)}]{Podszus}%
  \BibitemOpen
  \bibfield  {author} {\bibinfo {author} {\bibfnamefont {T.}~\bibnamefont {Podszus}}\ and\ \bibinfo {author} {\bibfnamefont {A.}~\bibnamefont {Di~Piazza}},\ }\bibfield  {title} {\bibinfo {title} {{High-energy behavior of strong-field QED in an intense plane wave}},\ }\href {https://doi.org/10.1103/PhysRevD.99.076004} {\bibfield  {journal} {\bibinfo  {journal} {Phys. Rev. D}\ }\textbf {\bibinfo {volume} {99}},\ \bibinfo {pages} {076004} (\bibinfo {year} {2019})},\ \Eprint {https://arxiv.org/abs/1812.08673} {arXiv:1812.08673} \BibitemShut {NoStop}%
\bibitem [{\citenamefont {Karimi}\ \emph {et~al.}(2009{\natexlab{a}})\citenamefont {Karimi}, \citenamefont {Piccirillo}, \citenamefont {Marrucci},\ and\ \citenamefont {Santamato}}]{Karimi}%
  \BibitemOpen
  \bibfield  {author} {\bibinfo {author} {\bibfnamefont {E.}~\bibnamefont {Karimi}}, \bibinfo {author} {\bibfnamefont {B.}~\bibnamefont {Piccirillo}}, \bibinfo {author} {\bibfnamefont {L.}~\bibnamefont {Marrucci}},\ and\ \bibinfo {author} {\bibfnamefont {E.}~\bibnamefont {Santamato}},\ }\bibfield  {title} {\bibinfo {title} {{Light propagation in a birefringent plate with topological charge}},\ }\href {https://doi.org/10.1364/OL.34.001225} {\bibfield  {journal} {\bibinfo  {journal} {Opt. Lett.}\ }\textbf {\bibinfo {volume} {34}},\ \bibinfo {pages} {1225} (\bibinfo {year} {2009}{\natexlab{a}})},\ \Eprint {https://arxiv.org/abs/0809.4220} {arXiv:0809.4220} \BibitemShut {NoStop}%
\bibitem [{\citenamefont {Karimi}\ \emph {et~al.}(2009{\natexlab{b}})\citenamefont {Karimi}, \citenamefont {Piccirillo}, \citenamefont {Nagali}, \citenamefont {Marrucci},\ and\ \citenamefont {Santamato}}]{Sorting}%
  \BibitemOpen
  \bibfield  {author} {\bibinfo {author} {\bibfnamefont {E.}~\bibnamefont {Karimi}}, \bibinfo {author} {\bibfnamefont {B.}~\bibnamefont {Piccirillo}}, \bibinfo {author} {\bibfnamefont {E.}~\bibnamefont {Nagali}}, \bibinfo {author} {\bibfnamefont {L.}~\bibnamefont {Marrucci}},\ and\ \bibinfo {author} {\bibfnamefont {E.}~\bibnamefont {Santamato}},\ }\bibfield  {title} {\bibinfo {title} {{Efficient generation and sorting of orbital angular momentum eigenmodes of light by thermally tuned q-plates}},\ }\href {https://doi.org/10.1063/1.3154549} {\bibfield  {journal} {\bibinfo  {journal} {Appl. Phys. Lett.}\ }\textbf {\bibinfo {volume} {94}},\ \bibinfo {pages} {231124} (\bibinfo {year} {2009}{\natexlab{b}})},\ \Eprint {https://arxiv.org/abs/0905.0562} {arXiv:0905.0562} \BibitemShut {NoStop}%
\bibitem [{\citenamefont {Cardano}\ \emph {et~al.}(2013)\citenamefont {Cardano}, \citenamefont {Karimi}, \citenamefont {Marrucci}, \citenamefont {de~Lisio},\ and\ \citenamefont {Santamato}}]{Cardano}%
  \BibitemOpen
  \bibfield  {author} {\bibinfo {author} {\bibfnamefont {F.}~\bibnamefont {Cardano}}, \bibinfo {author} {\bibfnamefont {E.}~\bibnamefont {Karimi}}, \bibinfo {author} {\bibfnamefont {L.}~\bibnamefont {Marrucci}}, \bibinfo {author} {\bibfnamefont {C.}~\bibnamefont {de~Lisio}},\ and\ \bibinfo {author} {\bibfnamefont {E.}~\bibnamefont {Santamato}},\ }\bibfield  {title} {\bibinfo {title} {{Generation and dynamics of optical beams with polarization singularities}},\ }\href {https://doi.org/10.1364/OE.21.008815} {\bibfield  {journal} {\bibinfo  {journal} {Opt. Express}\ }\textbf {\bibinfo {volume} {21}},\ \bibinfo {pages} {8815} (\bibinfo {year} {2013})},\ \Eprint {https://arxiv.org/abs/1211.4163} {arXiv:1211.4163} \BibitemShut {NoStop}%
\bibitem [{\citenamefont {S{\'a}nchez-L{\'o}pez}\ \emph {et~al.}(2019)\citenamefont {S{\'a}nchez-L{\'o}pez}, \citenamefont {Davis}, \citenamefont {Moreno}, \citenamefont {Cofr{\'e}},\ and\ \citenamefont {Cottrell}}]{Sanchez}%
  \BibitemOpen
  \bibfield  {author} {\bibinfo {author} {\bibfnamefont {M.~M.}\ \bibnamefont {S{\'a}nchez-L{\'o}pez}}, \bibinfo {author} {\bibfnamefont {J.~A.}\ \bibnamefont {Davis}}, \bibinfo {author} {\bibfnamefont {I.}~\bibnamefont {Moreno}}, \bibinfo {author} {\bibfnamefont {A.}~\bibnamefont {Cofr{\'e}}},\ and\ \bibinfo {author} {\bibfnamefont {D.~M.}\ \bibnamefont {Cottrell}},\ }\bibfield  {title} {\bibinfo {title} {{Gouy phase effects on propagation of pure and hybrid vector beams}},\ }\href {https://doi.org/10.1364/OE.27.002374} {\bibfield  {journal} {\bibinfo  {journal} {Opt. Express}\ }\textbf {\bibinfo {volume} {27}},\ \bibinfo {pages} {2374} (\bibinfo {year} {2019})}\BibitemShut {NoStop}%
\bibitem [{\citenamefont {Milione}\ \emph {et~al.}(2011)\citenamefont {Milione}, \citenamefont {Sztul}, \citenamefont {Nolan},\ and\ \citenamefont {Alfano}}]{Milione}%
  \BibitemOpen
  \bibfield  {author} {\bibinfo {author} {\bibfnamefont {G.}~\bibnamefont {Milione}}, \bibinfo {author} {\bibfnamefont {H.~I.}\ \bibnamefont {Sztul}}, \bibinfo {author} {\bibfnamefont {D.~A.}\ \bibnamefont {Nolan}},\ and\ \bibinfo {author} {\bibfnamefont {R.~R.}\ \bibnamefont {Alfano}},\ }\bibfield  {title} {\bibinfo {title} {{Higher-Order Poincar{\'e} Sphere, Stokes Parameters, and the Angular Momentum of Light}},\ }\href {https://doi.org/10.1103/PhysRevLett.107.053601} {\bibfield  {journal} {\bibinfo  {journal} {Phys. Rev. Lett.}\ }\textbf {\bibinfo {volume} {107}},\ \bibinfo {pages} {053601} (\bibinfo {year} {2011})}\BibitemShut {NoStop}%
\bibitem [{\citenamefont {Karimi}\ \emph {et~al.}(2010)\citenamefont {Karimi}, \citenamefont {Leach}, \citenamefont {Slussarenko}, \citenamefont {Piccirillo}, \citenamefont {Marrucci}, \citenamefont {Chen}, \citenamefont {She}, \citenamefont {Franke-Arnold}, \citenamefont {Padgett},\ and\ \citenamefont {Santamato}}]{Hybrid}%
  \BibitemOpen
  \bibfield  {author} {\bibinfo {author} {\bibfnamefont {E.}~\bibnamefont {Karimi}}, \bibinfo {author} {\bibfnamefont {J.}~\bibnamefont {Leach}}, \bibinfo {author} {\bibfnamefont {S.}~\bibnamefont {Slussarenko}}, \bibinfo {author} {\bibfnamefont {B.}~\bibnamefont {Piccirillo}}, \bibinfo {author} {\bibfnamefont {L.}~\bibnamefont {Marrucci}}, \bibinfo {author} {\bibfnamefont {L.}~\bibnamefont {Chen}}, \bibinfo {author} {\bibfnamefont {W.}~\bibnamefont {She}}, \bibinfo {author} {\bibfnamefont {S.}~\bibnamefont {Franke-Arnold}}, \bibinfo {author} {\bibfnamefont {M.~J.}\ \bibnamefont {Padgett}},\ and\ \bibinfo {author} {\bibfnamefont {E.}~\bibnamefont {Santamato}},\ }\bibfield  {title} {\bibinfo {title} {{Spin-orbit hybrid entanglement of photons and quantum contextuality}},\ }\href {https://doi.org/10.1103/PhysRevA.82.022115} {\bibfield  {journal} {\bibinfo  {journal} {Phys. Rev. A}\ }\textbf {\bibinfo {volume} {82}},\ \bibinfo {pages} {022115} (\bibinfo {year} {2010})},\ \Eprint {https://arxiv.org/abs/1103.3962} {arXiv:1103.3962} \BibitemShut {NoStop}%
\bibitem [{\citenamefont {Karimi}\ and\ \citenamefont {Boyd}(2015)}]{Boyd}%
  \BibitemOpen
  \bibfield  {author} {\bibinfo {author} {\bibfnamefont {E.}~\bibnamefont {Karimi}}\ and\ \bibinfo {author} {\bibfnamefont {R.~W.}\ \bibnamefont {Boyd}},\ }\bibfield  {title} {\bibinfo {title} {{Classical entanglement?}},\ }\href {https://doi.org/10.1126/science.aad7174} {\bibfield  {journal} {\bibinfo  {journal} {Science}\ }\textbf {\bibinfo {volume} {350}},\ \bibinfo {pages} {1172} (\bibinfo {year} {2015})}\BibitemShut {NoStop}%
\bibitem [{\citenamefont {McLaren}\ \emph {et~al.}(2015)\citenamefont {McLaren}, \citenamefont {Konrad},\ and\ \citenamefont {Forbes}}]{McLaren}%
  \BibitemOpen
  \bibfield  {author} {\bibinfo {author} {\bibfnamefont {M.}~\bibnamefont {McLaren}}, \bibinfo {author} {\bibfnamefont {T.}~\bibnamefont {Konrad}},\ and\ \bibinfo {author} {\bibfnamefont {A.}~\bibnamefont {Forbes}},\ }\bibfield  {title} {\bibinfo {title} {{Measuring the nonseparability of vector vortex beams}},\ }\href {https://doi.org/10.1103/PhysRevA.92.023833} {\bibfield  {journal} {\bibinfo  {journal} {Phys. Rev. A}\ }\textbf {\bibinfo {volume} {92}},\ \bibinfo {pages} {023833} (\bibinfo {year} {2015})}\BibitemShut {NoStop}%
\bibitem [{\citenamefont {Liao}\ \emph {et~al.}(2026{\natexlab{b}})\citenamefont {Liao}, \citenamefont {Wang},\ and\ \citenamefont {Wu}}]{LiaoOff}%
  \BibitemOpen
  \bibfield  {author} {\bibinfo {author} {\bibfnamefont {Y.}~\bibnamefont {Liao}}, \bibinfo {author} {\bibfnamefont {Q.-Y.}\ \bibnamefont {Wang}},\ and\ \bibinfo {author} {\bibfnamefont {Y.}~\bibnamefont {Wu}},\ }\href@noop {} {\bibinfo {title} {{Off-axis vortex scattering of electron-positron annihilation into a photon pair}}} (\bibinfo {year} {2026}{\natexlab{b}}),\ \Eprint {https://arxiv.org/abs/2601.07530} {arXiv:2601.07530} \BibitemShut {NoStop}%
\bibitem [{\citenamefont {Liu}\ \emph {et~al.}(2026{\natexlab{a}})\citenamefont {Liu}, \citenamefont {Geng},\ and\ \citenamefont {Ji}}]{LiuPacket}%
  \BibitemOpen
  \bibfield  {author} {\bibinfo {author} {\bibfnamefont {S.}~\bibnamefont {Liu}}, \bibinfo {author} {\bibfnamefont {X.}~\bibnamefont {Geng}},\ and\ \bibinfo {author} {\bibfnamefont {L.}~\bibnamefont {Ji}},\ }\href@noop {} {\bibinfo {title} {{Quantum Evolution of Vortex Wave Packets in External Strong Fields}}} (\bibinfo {year} {2026}{\natexlab{a}}),\ \Eprint {https://arxiv.org/abs/2612.21491} {arXiv:2612.21491} \BibitemShut {NoStop}%
\bibitem [{\citenamefont {Pohle}\ \emph {et~al.}(2026)\citenamefont {Pohle}, \citenamefont {Doyle}, \citenamefont {Ihde}, \citenamefont {Karbstein}, \citenamefont {Schreiber},\ and\ \citenamefont {Zepf}}]{Pohle}%
  \BibitemOpen
  \bibfield  {author} {\bibinfo {author} {\bibfnamefont {T.}~\bibnamefont {Pohle}}, \bibinfo {author} {\bibfnamefont {L.}~\bibnamefont {Doyle}}, \bibinfo {author} {\bibfnamefont {P.}~\bibnamefont {Ihde}}, \bibinfo {author} {\bibfnamefont {F.}~\bibnamefont {Karbstein}}, \bibinfo {author} {\bibfnamefont {J.}~\bibnamefont {Schreiber}},\ and\ \bibinfo {author} {\bibfnamefont {M.}~\bibnamefont {Zepf}},\ }\href@noop {} {\bibinfo {title} {{A homodyne detection scheme for all-optical photon-photon scattering experiments using 2D detectors}}} (\bibinfo {year} {2026}),\ \Eprint {https://arxiv.org/abs/2606.07460} {arXiv:2606.07460} \BibitemShut {NoStop}%
\bibitem [{\citenamefont {Liu}\ \emph {et~al.}(2026{\natexlab{b}})\citenamefont {Liu}, \citenamefont {Cao}, \citenamefont {Xue}, \citenamefont {Hu}, \citenamefont {Liu}, \citenamefont {Li}, \citenamefont {Li}, \citenamefont {Xu}, \citenamefont {Liu}, \citenamefont {Wang}, \citenamefont {Zou}, \citenamefont {Yin}, \citenamefont {Li},\ and\ \citenamefont {Yu}}]{HybridGamma}%
  \BibitemOpen
  \bibfield  {author} {\bibinfo {author} {\bibfnamefont {S.-M.}\ \bibnamefont {Liu}}, \bibinfo {author} {\bibfnamefont {Y.}~\bibnamefont {Cao}}, \bibinfo {author} {\bibfnamefont {K.}~\bibnamefont {Xue}}, \bibinfo {author} {\bibfnamefont {L.-X.}\ \bibnamefont {Hu}}, \bibinfo {author} {\bibfnamefont {X.-Y.}\ \bibnamefont {Liu}}, \bibinfo {author} {\bibfnamefont {X.-Y.}\ \bibnamefont {Li}}, \bibinfo {author} {\bibfnamefont {C.-Z.}\ \bibnamefont {Li}}, \bibinfo {author} {\bibfnamefont {X.-R.}\ \bibnamefont {Xu}}, \bibinfo {author} {\bibfnamefont {K.}~\bibnamefont {Liu}}, \bibinfo {author} {\bibfnamefont {W.-Q.}\ \bibnamefont {Wang}}, \bibinfo {author} {\bibfnamefont {D.-B.}\ \bibnamefont {Zou}}, \bibinfo {author} {\bibfnamefont {Y.}~\bibnamefont {Yin}}, \bibinfo {author} {\bibfnamefont {J.-X.}\ \bibnamefont {Li}},\ and\ \bibinfo {author} {\bibfnamefont {T.-P.}\ \bibnamefont {Yu}},\ }\bibfield  {title} {\bibinfo {title} {{Generation of polarization-tunable hybrid cylindrical vector $\gamma$ rays from rotating electron beams}},\ }\href {https://doi.org/10.1017/hpl.2026.10121} {\bibfield  {journal} {\bibinfo  {journal} {High Power Laser Sci. Eng.}\ }\textbf {\bibinfo {volume} {14}},\ \bibinfo {pages} {e14} (\bibinfo {year} {2026}{\natexlab{b}})},\ \Eprint {https://arxiv.org/abs/2512.09268} {arXiv:2512.09268} \BibitemShut {NoStop}%
\bibitem [{\citenamefont {Radier}\ \emph {et~al.}(2022)\citenamefont {Radier}, \citenamefont {Chalus}, \citenamefont {Charbonneau}, \citenamefont {Thambirajah}, \citenamefont {Deschamps}, \citenamefont {David}, \citenamefont {Barbe}, \citenamefont {Etter}, \citenamefont {Matras}, \citenamefont {Ricaud}, \citenamefont {Leroux}, \citenamefont {Richard}, \citenamefont {Lureau}, \citenamefont {Baleanu}, \citenamefont {Banici}, \citenamefont {Gradinariu}, \citenamefont {Caldararu}, \citenamefont {Capiteanu}, \citenamefont {Naziru}, \citenamefont {Diaconescu}, \citenamefont {Iancu}, \citenamefont {Dabu}, \citenamefont {Ursescu}, \citenamefont {Dancus}, \citenamefont {Ur}, \citenamefont {Tanaka},\ and\ \citenamefont {Zamfir}}]{ELI}%
  \BibitemOpen
  \bibfield  {author} {\bibinfo {author} {\bibfnamefont {C.}~\bibnamefont {Radier}}, \bibinfo {author} {\bibfnamefont {O.}~\bibnamefont {Chalus}}, \bibinfo {author} {\bibfnamefont {M.}~\bibnamefont {Charbonneau}}, \bibinfo {author} {\bibfnamefont {S.}~\bibnamefont {Thambirajah}}, \bibinfo {author} {\bibfnamefont {G.}~\bibnamefont {Deschamps}}, \bibinfo {author} {\bibfnamefont {S.}~\bibnamefont {David}}, \bibinfo {author} {\bibfnamefont {J.}~\bibnamefont {Barbe}}, \bibinfo {author} {\bibfnamefont {E.}~\bibnamefont {Etter}}, \bibinfo {author} {\bibfnamefont {G.}~\bibnamefont {Matras}}, \bibinfo {author} {\bibfnamefont {S.}~\bibnamefont {Ricaud}}, \bibinfo {author} {\bibfnamefont {V.}~\bibnamefont {Leroux}}, \bibinfo {author} {\bibfnamefont {C.}~\bibnamefont {Richard}}, \bibinfo {author} {\bibfnamefont {F.}~\bibnamefont {Lureau}}, \bibinfo {author} {\bibfnamefont {A.}~\bibnamefont {Baleanu}}, \bibinfo {author} {\bibfnamefont {R.}~\bibnamefont {Banici}}, \bibinfo {author} {\bibfnamefont {A.}~\bibnamefont {Gradinariu}}, \bibinfo {author} {\bibfnamefont {C.}~\bibnamefont {Caldararu}}, \bibinfo {author} {\bibfnamefont {C.}~\bibnamefont {Capiteanu}}, \bibinfo {author} {\bibfnamefont {A.}~\bibnamefont {Naziru}}, \bibinfo {author} {\bibfnamefont {B.}~\bibnamefont {Diaconescu}}, \bibinfo {author} {\bibfnamefont {V.}~\bibnamefont {Iancu}}, \bibinfo {author} {\bibfnamefont {R.}~\bibnamefont {Dabu}}, \bibinfo {author} {\bibfnamefont {D.}~\bibnamefont {Ursescu}}, \bibinfo {author} {\bibfnamefont {I.}~\bibnamefont {Dancus}}, \bibinfo {author} {\bibfnamefont {C.~A.}\ \bibnamefont {Ur}}, \bibinfo {author} {\bibfnamefont {K.~A.}\ \bibnamefont {Tanaka}},\ and\ \bibinfo {author} {\bibfnamefont {N.~V.}\ \bibnamefont {Zamfir}},\ }\bibfield  {title} {\bibinfo {title} {{10 PW peak power femtosecond laser pulses at ELI-NP}},\ }\href {https://doi.org/10.1017/hpl.2022.11} {\bibfield  {journal} {\bibinfo  {journal} {High Power Laser Sci. Eng.}\ }\textbf {\bibinfo {volume} {10}},\ \bibinfo {pages} {e21} (\bibinfo {year} {2022})}\BibitemShut {NoStop}%
\bibitem [{\citenamefont {Za{\"i}m}\ \emph {et~al.}(2020)\citenamefont {Za{\"i}m}, \citenamefont {Gu{\'e}not}, \citenamefont {Chopineau}, \citenamefont {Denoeud}, \citenamefont {Lundh}, \citenamefont {Vincenti}, \citenamefont {Qu{\'e}r{\'e}},\ and\ \citenamefont {Faure}}]{Vector}%
  \BibitemOpen
  \bibfield  {author} {\bibinfo {author} {\bibfnamefont {N.}~\bibnamefont {Za{\"i}m}}, \bibinfo {author} {\bibfnamefont {D.}~\bibnamefont {Gu{\'e}not}}, \bibinfo {author} {\bibfnamefont {L.}~\bibnamefont {Chopineau}}, \bibinfo {author} {\bibfnamefont {A.}~\bibnamefont {Denoeud}}, \bibinfo {author} {\bibfnamefont {O.}~\bibnamefont {Lundh}}, \bibinfo {author} {\bibfnamefont {H.}~\bibnamefont {Vincenti}}, \bibinfo {author} {\bibfnamefont {F.}~\bibnamefont {Qu{\'e}r{\'e}}},\ and\ \bibinfo {author} {\bibfnamefont {J.}~\bibnamefont {Faure}},\ }\bibfield  {title} {\bibinfo {title} {{Interaction of Ultraintense Radially-Polarized Laser Pulses with Plasma Mirrors}},\ }\href {https://doi.org/10.1103/PhysRevX.10.041064} {\bibfield  {journal} {\bibinfo  {journal} {Phys. Rev. X}\ }\textbf {\bibinfo {volume} {10}},\ \bibinfo {pages} {041064} (\bibinfo {year} {2020})}\BibitemShut {NoStop}%
\bibitem [{\citenamefont {Wei}\ \emph {et~al.}(2026)\citenamefont {Wei}, \citenamefont {Chen}, \citenamefont {Wang}, \citenamefont {He}, \citenamefont {Hu}, \citenamefont {Zhu}, \citenamefont {Xu}, \citenamefont {Zhou}, \citenamefont {Jia}, \citenamefont {Ge}, \citenamefont {Lu}, \citenamefont {Li}, \citenamefont {Liu}, \citenamefont {Chen}, \citenamefont {Chen}, \citenamefont {Polynkin}, \citenamefont {Li}, \citenamefont {Yan},\ and\ \citenamefont {Zhang}}]{Wei}%
  \BibitemOpen
  \bibfield  {author} {\bibinfo {author} {\bibfnamefont {M.}~\bibnamefont {Wei}}, \bibinfo {author} {\bibfnamefont {S.}~\bibnamefont {Chen}}, \bibinfo {author} {\bibfnamefont {Y.}~\bibnamefont {Wang}}, \bibinfo {author} {\bibfnamefont {P.-L.}\ \bibnamefont {He}}, \bibinfo {author} {\bibfnamefont {X.}~\bibnamefont {Hu}}, \bibinfo {author} {\bibfnamefont {M.}~\bibnamefont {Zhu}}, \bibinfo {author} {\bibfnamefont {H.}~\bibnamefont {Xu}}, \bibinfo {author} {\bibfnamefont {W.}~\bibnamefont {Zhou}}, \bibinfo {author} {\bibfnamefont {J.}~\bibnamefont {Jia}}, \bibinfo {author} {\bibfnamefont {X.}~\bibnamefont {Ge}}, \bibinfo {author} {\bibfnamefont {L.}~\bibnamefont {Lu}}, \bibinfo {author} {\bibfnamefont {B.}~\bibnamefont {Li}}, \bibinfo {author} {\bibfnamefont {F.}~\bibnamefont {Liu}}, \bibinfo {author} {\bibfnamefont {M.}~\bibnamefont {Chen}}, \bibinfo {author} {\bibfnamefont {L.}~\bibnamefont {Chen}}, \bibinfo {author} {\bibfnamefont {P.}~\bibnamefont {Polynkin}}, \bibinfo {author} {\bibfnamefont {J.-X.}\ \bibnamefont {Li}}, \bibinfo {author} {\bibfnamefont {W.}~\bibnamefont {Yan}},\ and\ \bibinfo {author} {\bibfnamefont {J.}~\bibnamefont {Zhang}},\ }\bibfield  {title} {\bibinfo {title} {{Experimental Evidence of Vortex $\gamma$ Photons in All-Optical Inverse Compton Scattering}},\ }\href {https://doi.org/10.1103/92v4-bzp2} {\bibfield  {journal} {\bibinfo  {journal} {Phys. Rev. Lett.}\ }\textbf {\bibinfo {volume} {136}},\ \bibinfo {pages} {025001} (\bibinfo {year} {2026})},\ \Eprint {https://arxiv.org/abs/2503.18843} {arXiv:2503.18843} \BibitemShut {NoStop}%
\bibitem [{\citenamefont {Chen}\ \emph {et~al.}(2026)\citenamefont {Chen}, \citenamefont {Niu},\ and\ \citenamefont {Chen}}]{ChenNRF}%
  \BibitemOpen
  \bibfield  {author} {\bibinfo {author} {\bibfnamefont {H.~L.}\ \bibnamefont {Chen}}, \bibinfo {author} {\bibfnamefont {Y.~F.}\ \bibnamefont {Niu}},\ and\ \bibinfo {author} {\bibfnamefont {F.~Q.}\ \bibnamefont {Chen}},\ }\href@noop {} {\bibinfo {title} {{Probing Vortex $\gamma$ Photons via Nuclear Resonance Fluorescence}}} (\bibinfo {year} {2026}),\ \Eprint {https://arxiv.org/abs/2608.16533} {arXiv:2608.16533} \BibitemShut {NoStop}%
\bibitem [{\citenamefont {Wootters}(1998)}]{Wootters}%
  \BibitemOpen
  \bibfield  {author} {\bibinfo {author} {\bibfnamefont {W.~K.}\ \bibnamefont {Wootters}},\ }\bibfield  {title} {\bibinfo {title} {{Entanglement of Formation of an Arbitrary State of Two Qubits}},\ }\href {https://doi.org/10.1103/PhysRevLett.80.2245} {\bibfield  {journal} {\bibinfo  {journal} {Phys. Rev. Lett.}\ }\textbf {\bibinfo {volume} {80}},\ \bibinfo {pages} {2245} (\bibinfo {year} {1998})},\ \Eprint {https://arxiv.org/abs/quant-ph/9709029} {arXiv:quant-ph/9709029} \BibitemShut {NoStop}%
\end{thebibliography}%
\end{document}